\documentclass{article}
\pdfoutput=1

\usepackage{microtype}
\usepackage{graphicx} 
\graphicspath{{./standalone/}}

\usepackage{amsmath,amssymb,amsthm}

\usepackage[shortlabels]{enumitem}

\usepackage{comment}
\usepackage{geometry}
\usepackage{tikz}
\usepackage{enumitem}
\usetikzlibrary{calc, intersections, fpu}
\usetikzlibrary{arrows.meta} 
\usetikzlibrary{decorations.text}
\usepackage{seqsplit} 
\usepackage{caption} 
\usepackage{float}
\usepackage{placeins}

\usepackage[colorlinks, citecolor=blue, linkcolor=blue, citecolor=green!60!purple, backref=page]{hyperref}
\usepackage[capitalise,noabbrev]{cleveref}

\Crefname{question}{Question}{Questions}
\Crefname{method}{Procedure}{Procedures}

\newcommand{\Regina}{Regina}
\newcommand{\SnapPy}{SnapPy}
\newcommand{\GAP}{GAP}
\newcommand{\KnotSum}{\mathop{\#}}
\newcommand{\Sp}{\mathbb{S}}
\newcommand{\R}{\mathbb{R}}
\newcommand{\T}{\mathcal{T}}
\newcommand{\emphdef}[1]{\textbf{#1}}
\newcommand{\twrfont}[1]{{\fontfamily{qcr}\selectfont #1}}
\newcommand{\rhard}{R-hard}
\newcommand{\phard}{PR-hard}
\newcommand{\shard}{\SnapPy-tough}
\newcommand{\rehard}{\Regina-tough}
\newcommand{\vrehard}{\Regina-$8.0$-tough}
\newcommand{\thard}[1]{$#1$-hard}
\newcommand{\manifold}{\mathcal{M}}
\newcommand{\pachner}{\mathcal{P}}

\newtheorem{question}{Question}
\newtheorem{method}{Procedure}

\title{Hard knot diagrams and hard triangulations}
\author{Alexander He\thanks{University of Sydney, Sydney, a.he@uqconnect.edu.au} \and Corentin Lunel\thanks{Charles University, Prague, Czechia, corentin.lunel@kam.mff.cuni.cz}}
\date{}

\begin{document}

\maketitle

\begin{abstract}
It is widely known that there exist diagrams of knots which require additional crossings to be simplified using Reidemeister moves.
However, these diagrams are hard only in theory, and experimentally they are easily handled by long-refined heuristics.
In this work, we provide procedures to generate diagrams of knots, including the trivial knot, that are hard in theory, and also hard in practice for the state-of-the-art software packages Regina and SnapPy.
Furthermore, we exhibit the first ever experimentally hard triangulations of the solid torus and the $3$-sphere, together with procedures to generate them;
this includes $8720$ triangulations which are counterexamples to Burton's conjecture that all $1$-vertex $3$-spheres can be simplified using excess height at most $2$.
We compile thousands of such hard instances, together with implementations of our procedures, in a public repository.
\end{abstract}

\section{Introduction}
\label{sec_intro}

Although major fundamental problems of $3$-dimensional topology, such as deciding if two given knots are the same (\textsc{knot equivalence}) or if two given $3$-manifolds are the same (\textsc{3-manifold homeomorphism}), are known to be decidable, the best algorithms to date are unfortunately vastly intractable in practice.
Indeed, as a consequence of Thurston's geometrisation conjecture, famously proved by Perelman~\cite{Perelman_entropy, Perelman_extinction_time, Perelman_surgery}, Kuperberg~\cite{Kuperberg_elem_rec} proved that the complexity of \textsc{3-manifold homeomorphism} is elementary recursive: it is bounded above by a tower of exponentials of constant, but unknown, size.
Furthermore, known algorithms to tackle knot equivalence do so by comparing their exteriors (this is equivalent via Gordon-Luecke Theorem~\cite{Gordon_Luecke}), or by transforming one of the diagrams into the other.
In the former case, the complexity for an exact algorithm is at least that of \textsc{manifold homeomorphism}.
In the latter case, the best bound on the complexity of such a diagrammatic transformation exploits an upper bound of Lackenby~\cite{Lackenby_upper_reidemeister}, which is again a tower of exponentials: in this case, a tower of $2$s with an $n$ at the top of height $c^n$, where $c = 10^{1000000}$ and $n$ is the total number of crossings of the two input diagrams.

However, several highly effective software programs have been developed to tackle these questions in practice by relying, to some extent, on heuristics that have been honed over many years.
In this paper, we challenge the limits of two state-of-the-art software packages for computing with knots and manifolds, namely \Regina~\cite{Regina} and \SnapPy~\cite{SnapPy}, by designing hard instances (with precise definitions of hard that will be defined later) of knot diagrams and of triangulations of the $3$-sphere $\Sp^3$.
\Regina~\cite{Regina} is a software package for low-dimensional topology, focused on manifolds of dimension $3$ and $4$, as well as knots, links, normal surfaces, and angle structures. \SnapPy~\cite{SnapPy} aims to study the geometry and topology of $3$-manifolds, with a focus on hyperbolic structures.
Both are actively maintained and developed, and both play an important role in research in computational geometry and topology.

Most notably, we present here the first ever substantial database of experimentally hard triangulations of $3$-manifolds.
We hope that these hard $3$-manifold triangulations will serve as a source of inspiration and testing ground for new computational techniques on $3$-manifolds, in a similar fashion to how hard knot diagrams have inspired new research on knots and links.

\subsection{Hard knot diagrams}

\begin{figure}[htbp]
\begin{center}
\includegraphics[scale=1]{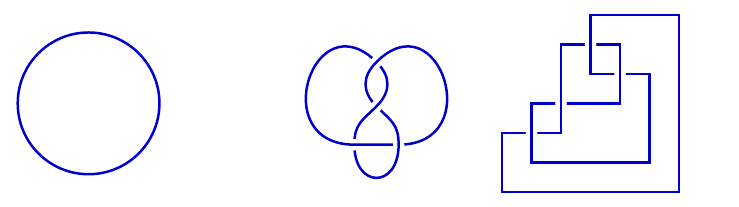}
\caption{Left: a diagram of the unknot.
Right: two diagrams of the figure-eight knot;
the rightmost one is a rectangular diagram.}
\label{pic_8-knot}
\end{center}
\end{figure}

\begin{figure}[htbp]
\centering
\begin{tikzpicture}
\begin{scope}[shift={(-3.6,0)}]
    \node[inner xsep=1pt, inner ysep=1pt] (before) at (0,0) {
        \includegraphics[scale=1]{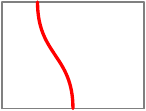}
    };
    \node[inner xsep=1pt, inner ysep=1pt] (after) at (4,0) {
        \includegraphics[scale=1]{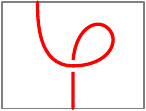}
    };
    \draw[thick, line cap=round, Stealth-Stealth] (before.east) -- node[above, inner sep=1pt]{RI} (after.west);
\end{scope}

\begin{scope}[shift={(3.6,0)}]
    \node[inner xsep=1pt, inner ysep=1pt] (before) at (0,0) {
        \includegraphics[scale=1]{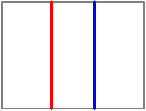}
    };
    \node[inner xsep=1pt, inner ysep=1pt] (after) at (4,0) {
        \includegraphics[scale=1]{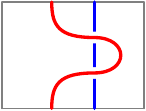}
    };
    \draw[thick, line cap=round, Stealth-Stealth] (before.east) -- node[above, inner sep=1pt]{RII} (after.west);
\end{scope}

\begin{scope}[shift={(0,-2.5)}]
    \node[inner xsep=1pt, inner ysep=1pt] (before) at (0,0) {
        \includegraphics[scale=1]{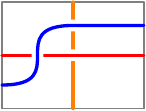}
    };
    \node[inner xsep=1pt, inner ysep=1pt] (after) at (4,0) {
        \includegraphics[scale=1]{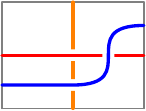}
    };
    \draw[thick, line cap=round, Stealth-Stealth] (before.east) -- node[above, inner sep=1pt]{RIII} (after.west);
\end{scope}

\end{tikzpicture}
\caption{The three classical Reidemeister moves.}
\label{fig:reidS3}
\end{figure}

It was proved a century ago that knots, which are intrinsically $3$-dimensional objects, can be entirely studied via their \emphdef{diagrams}, which are unambiguous $2$-dimensional drawings of the knot (see \cref{pic_8-knot}).
More precisely, the Reidemeister theorem~\cite{AlexanderBriggs_KnottedCurves,Reidemeister_reide_th} states that any two knot diagrams represent equivalent knots, i.e. knots which are ambient isotopic, if and only if one can be transformed into the other one by a sequence of planar isotopies and local moves, called \emphdef{Reidemeister moves}, pictured in \cref{fig:reidS3}.
This result has strong algorithmic implications since it discretises both the input, from a knot to a decorated $4$-regular planar graph, and its transformations, from ambient isotopies to sequences of local moves.
Indeed, applying Reidemeister moves in a random or brute-force manner until some property is satisfied is a conceptually straightforward (but not necessarily effective) algorithmic design.

This ties into an old aspiration in knot theory: designing an algorithm which monotonically reduces knot diagrams -- that is, an algorithm which finds a sequence of modifications that transforms the knot without ever increasing its ``complexity'' (a natural notion of complexity being, for example, the number of crossings).
Unfortunately, if one uses only the classical Reidemeister moves, then there exist diagrams $D$ of knots and links that are hard in the following sense: $D$ can be transformed to a simpler diagram (that is, a diagram with fewer crossings), but any sequence of moves leading to such a simpler diagram \emph{must} go through some intermediate diagram with strictly \emph{more} crossings than $D$.
We will call such diagrams \emphdef{\rhard};
see~\cite{Mesmay_hard_unknot, Lunel_splitting, Lunel_splitting_socg,Applebaum_unknotting} and the references therein for details and examples of \rhard{} diagrams (called \emph{culprits} or \emph{hard diagrams} in these references).
Notably, there exist \rhard{} diagrams of the simplest possible knot: the \emphdef{unknot}, which is the only knot admitting a diagram with no crossings (see left of Figure~\ref{pic_8-knot}).
The \textsc{unknot recognition} problem -- that is, deciding whether a given knot is the unknot -- is a central problem of knot theory.

This notion of ``hardness'' is sensitive to the type of diagrams considered, as well as to the combinatorial moves allowed.
There are many other settings in which hard instances of unknots are known to exist, including Legendrian knots~\cite{Breen_legendrian_unknot}, petal diagrams~\cite{Vernitski_petal_unknot}, and (very recently) braids~\cite{Vernitski_hard_braids}.
Notably however, for \textbf{rectangular diagrams} of the unknot -- i.e., diagrams laid out on a grid, where vertical strands cross over horizontal strands at every crossing (see \cref{pic_8-knot}) -- Dynnikov~\cite{Dynnikov_arc} gave a stunning proof that monotonic simplification for its associated complexity is always possible (for such rectangular diagrams, the complexity is the size of the grid).

\begin{figure}[htbp]
\centering
\includegraphics[scale=1]{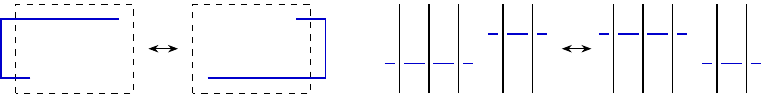}
\caption{Two of Dynnikov's non-local moves. Left: cyclic permutation of edges. Right: interchanging of horizontal edges.}
\label{pic_dynnikov}
\end{figure}

One of the characteristics of Dynnikov's moves for rectangular diagrams is that they are non-local (see Figure~\ref{pic_dynnikov}), and so it is intuitive that these moves would be more powerful than the highly local Reidemeister moves.
Indeed, one Dynnikov move can encompass an arbitrarily large number of Reidemeister moves.

\begin{figure}[htbp]
\centering
\begin{tikzpicture}
    \node[inner xsep=4pt, inner ysep=2pt] (before) at (0,0) {
        \includegraphics[scale=1]{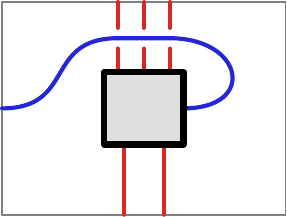}
    };
    \node[inner xsep=4pt, inner ysep=2pt] (after) at (6.5,0) {
        \includegraphics[scale=1]{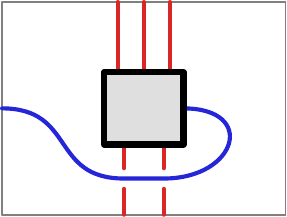}
    };
    \draw[thick, line cap=round, -Stealth] (before.east) -- (after.west);
\end{tikzpicture}
\caption{A strand-pickup move that replaces $i=3$ consecutive overcrossings with $j=2$ consecutive overcrossings.}
\label{fig:strandPickup}
\end{figure}

Along the same lines, \SnapPy\ extends the Reidemeister moves to include a more powerful, non-local move, namely \textbf{(descending) strand-pickup} move \cite[Section 8]{Dunfield_link_exterior}, which replaces $i$ consecutive overcrossings (resp., undercrossings) with $j$ consecutive overcrossings (resp., undercrossings), for some $i>j$; see \cref{fig:strandPickup}.
These are a special case of the $(i,j)$-pass moves that have played a helpful role in the tabulation of prime knots up to $20$ crossings~\cite{Burton_350knots,Thistlethwaite_table,Thistlethwaite_prime}.
We will explicitly include the adjective ``descending'' whenever we wish to emphasise that the strand-pickup moves require $i > j$.

\rhard{} diagrams of the unknot have been a longstanding topic of research in knot theory;
see~\cite[Problem 1.78]{K3_list} or~\cite{Question_mathover_hard_unknot}.
Over the years many \rhard{} candidates have been suggested~\cite{Goeritz_unknot, Ochiai_proj_unknot, Kauffman_untangling},
which have since been confirmed (or not) to be \rhard{}, as part of a detailed study of hard unknots~\cite{Mesmay_hard_unknot}, using an exhaustive search on their Reidemeister graphs.
However, most of these \rhard{} diagrams appear to simplify seamlessly with a larger toolbox of moves, such as the strand-pickup moves included in \SnapPy.
This raises the question of whether there exist knot diagrams that are \emph{hard} for Reidemeister moves and descending strand-pickup moves.
In other words, under Reidemeister moves and descending strand-pickup moves, does there exist a knot diagram $D$ such that any sequence of moves yielding a diagram with fewer crossings than $D$ involves that at least one intermediate diagram has more crossings than $D$?
Such knot diagrams will be called \emphdef{\phard{}}.

\begin{question}\label{qu_phard}
Do there exist \phard{} knot diagrams?
\end{question}

If such diagrams exist, then we would further like to design a procedure\footnote{%
We use the term ``procedure'', rather than ``algorithm'', since we are mainly interested in producing outputs in reasonable time in practice, and do not insist on a theoretical guarantee of termination.}
to randomly generate them.
Such a procedure would, for instance, provide an on-demand source of hard examples on which to test new algorithmic techniques for manipulating knots.

\begin{question}\label{qu_gen_phard}
Is there a procedure to randomly generate \phard{} knot diagrams?
\end{question}

It would be particularly interesting if these questions could be answered affirmatively even for the simplest possible knot -- i.e., with diagrams of the unknot:

\begin{question}\label{qu_unknot_phard}
Do there exist \phard{} diagrams of the unknot?
If so, is there a procedure to randomly generate them?
\end{question}

Some of these questions already admitted (partial) answers which we review in Section~\ref{subs_related_works}.
Although these questions are phrased in terms of well-defined theoretical notions of hardness, we will also study diagrams which are experimentally hard.
Since the simplification algorithms from \Regina\ and \SnapPy\ involve randomised heuristics, experimental hardness may be a fragile notion, at least for some instances.
In this paper, we consider a knot diagram to be \emphdef{\rehard{}} (resp. \emphdef{\shard{}}) if it does not have the minimum number of crossings, but nevertheless resists repeated simplification attempts using the heuristics in \Regina\ (resp. \SnapPy).
Note that the most powerful version of \SnapPy's simplification algorithm, namely the \twrfont{global} mode of the \twrfont{simplify()}~\cite{SnapPy_doc_link} function,
tries to monotonically simplify the input instance using Reidemeister moves and strand-pickup moves, which means that any \phard{} instance is robustly \shard{}:
it can never be simplified using \SnapPy.

\subsection{Hard triangulations} 

\begin{figure}[htbp]
\begin{center}
\includegraphics[scale=1]{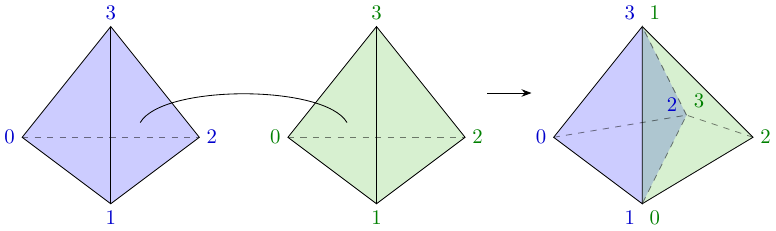}
\caption{An example of gluing two tetrahedra.
Face $123$ of the blue tetrahedron is identified with face $013$ of the green one via the gluing
$\textcolor{blue}{123} - \textcolor{green!50!black}{031}$.}
\label{pic_gluing_ex}
\end{center}
\end{figure}

\Regina\ and \SnapPy\ mostly focus on the study of $3$-manifolds, so it is natural to ask analogous questions about $3$-manifolds and their triangulations.
A $3$-manifold always admits a \emphdef{triangulation}~\cite{Moise_Geometric_2-3, Schultens_intro_3manifolds}, i.e., an encoding by a finite number of tetrahedra whose faces are glued together as illustrated in Figure~\ref{pic_gluing_ex}
(see Section~\ref{sec_preliminaries} for a more precise definition). 

\begin{figure}[htbp]
\begin{center}
\includegraphics[scale=1]{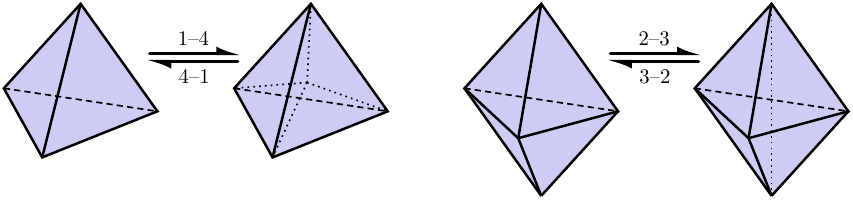}
\caption{The Pachner moves for $3$-manifold triangulations. Left: $1$--$4$ and $4$--$1$. Right: $2$--$3$ and $3$--$2$.}
\label{pic_pachner_def}
\end{center}
\end{figure}

Similarly to knots, every $3$-manifold admits infinitely many different representations (triangulations in our case), which can be transformed from one into the other via finite sets of combinatorial moves.
A classical set of moves is given by the \emphdef{Pachner moves} (also called bistellar moves or bistellar flips), which connect any two triangulations of a piecewise linear manifold (of any dimension)~\cite{Pachner_eq}.
In dimension $3$, we have the four Pachner moves pictured in Figure~\ref{pic_pachner_def}.
The $1$--$4$ subdivides a single tetrahedron into $4$ tetrahedra meeting at a new shared vertex.
The $2$--$3$ replaces two distinct tetrahedra sharing a face with three tetrahedra joined along a new shared edge.
Finally, the $4$--$1$ and $3$--$2$ are the inverse operations of these previous two moves.
The natural measure of complexity of a triangulation $\T$ is its number of tetrahedra, denoted \emphdef{$| \T |$}.
Note that, unlike Reidemeister moves in the framework of knots, the complexity of a triangulation is necessarily modified by any Pachner move.

It is easy to find $3$-manifold triangulations which are ``local minima'', in the sense that triangulations of the same manifold with fewer tetrahedra exist, yet no $3$--$2$ or $4$--$1$ moves can be performed.
Hence, to give a more interesting notion of hardness in this context, we consider a triangulation $\T$ to be \emphdef{\thard{k}} if no triangulation $\T'$ such that $|\T'| < |\T|$ can be obtained from $\T$ by a sequence of Pachner moves without passing through a triangulation with more than $|\T| + k$ tetrahedra.

The downside of this theoretical notion of hardness is that it is difficult to check, since in general verifying \thard{k}ness requires enumerating a set of triangulations whose size increases at least exponentially with $k$.
Hence, we are also interested in experimental hardness for triangulations.
We focus on hardness for \Regina, since we are mainly interested in triangulations of compact $3$-manifolds such as $\Sp^3$, whereas \SnapPy\ is tailored for ideal triangulations of non-compact $3$-manifolds.
To be precise, a triangulation is \emphdef{\rehard} if it does not have the minimum number of tetrahedra, but repeatedly resists simplification using the triangulation simplification heuristics from \Regina.
This leads us to natural analogues of Questions~\ref{qu_phard},~\ref{qu_gen_phard}, and~\ref{qu_unknot_phard} for triangulations.

\begin{question}\label{qu_tri_hard}
Do there exist \rehard{} triangulations or \thard{k} triangulations of $3$-manifolds for small values of $k$? 
\end{question}

\begin{question}\label{qu_tri_gen}
Does there exist a method to generate \rehard{} triangulations or \thard{k} triangulations of $3$-manifolds for small values of $k$? 
\end{question}

\begin{question}\label{qu_tri_sphere}
What are the answers to Question~\ref{qu_tri_hard} and Question~\ref{qu_tri_gen} when restricted to the $3$-sphere, the simplest closed $3$-manifold?
\end{question}

Although many questions remain open concerning hard knot diagrams, examples of hard or tough knot diagrams are nevertheless much more abundant than examples of $3$-manifold triangulations that are comparably difficult to simplify (see for example \cite[Section 4]{Dunfield_link_exterior}).
Indeed, when dealing with a knot in practice, it is frequently more fruitful to manipulate a triangulation of the knot exterior, and consider combinatorial moves on the triangulation instead.
Furthermore, based on extensive experiments with small triangulations, Burton conjectured~\cite[Conjecture 1]{Burton_Pachner_sphere} that no $1$-vertex triangulation of $\Sp^3$ is \thard{2} (or worse).

\subsection{Our results}

We provide affirmative answers to all of \cref{qu_gen_phard,qu_phard,qu_tri_gen,qu_tri_hard,qu_tri_sphere,qu_unknot_phard}, except for the \thard{k}ness parts of \cref{qu_tri_gen,qu_tri_sphere}.
The exception is not because \thard{k}ness is ruled out for the generated triangulations, but rather because the triangulations are typically far too large to perform the exhaustive searches that would be necessary to verify \thard{k}ness.

At a high level, our procedures for generating tough or hard instances all follow the same general idea.
The starting point is a method for designing ``intricate'' instances.
These are then brought to local minima, using existing simplification heuristics in \Regina\ and/or \SnapPy, to obtain candidates for tough or hard instances.
Our procedures then work by repeatedly generating such candidates until we find one which can be respectively certified tough or hard. 
Designing the intricate instances so that they lead to non-global minima sufficiently often is the trickiest part of the whole process;
indeed, the fact that this is so surprisingly difficult to do is a testament to the effectiveness of currently available simplification tools.

We describe the procedures precisely in \cref{sec_hard_knots,sec_hard_tri}, and also discuss their observed performance over many (at least $1000$) iterations.
The implementations and the experimental data are available at \url{https://github.com/AlexHe98/hardknot}.

For \cref{qu_phard}, as part of the work in~\cite{He_factorisation, He_factorisation_arxiv}, a heuristic, born from a conversation with Nathan Dunfield, was developed for sampling hard diagrams of composite knots;
however, the details were not written at the time.
The sampling relied on \SnapPy's global simplification, so although the sampled diagrams were not verified to be \phard, they were at least \shard{}, and hence reasonable candidates for \phard{}ness.

In short (see Section~\ref{sec_hard_knots} for details), the procedure used there samples two prime knots $K_0$ and $K_1$, converts these into braids, and then overlaps them with their strands interleaved to get a new braid $\beta$.
The ends of the strands of $\beta$ are then connected together in such a way as to obtain a diagram of the composite knot $K_0 \KnotSum K_1$.
This gives a diagram which has no reason to be \phard.
Applying \SnapPy's global simplification then produces a new diagram which, if it is not obviously composite, is a candidate to be \phard.
The procedure repeatedly generates such candidates until it finds one for which \phard{}ness can be certified by an exhaustive search.
Experimentally, if this procedure begins with prime knots with at most $15$ crossings sampled from \SnapPy's database, then it succeeds in generating a \phard\ diagram after generating, on average, around $22$ diagrams.
This provides positive answers to \cref{qu_phard,qu_gen_phard}.

\begin{figure}[htbp]
\begin{center}
\includegraphics[scale=1]{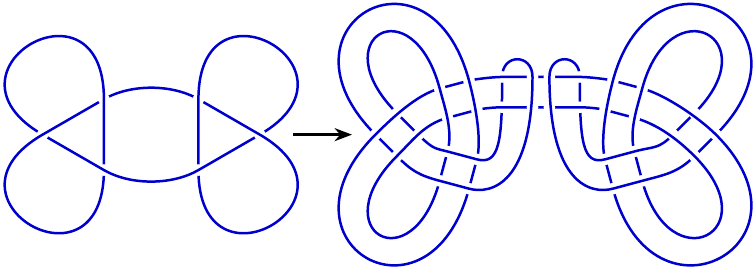}
\caption{A diagram of the unknot from~\cite[Figure~6.1]{Freedman_unknot}, constructed from two trefoil knots with opposite chirality.}
\label{pic_unknot_Freedman}
\end{center}
\end{figure}

\begin{figure}[htbp]
\begin{center} 
\includegraphics[scale=0.8]{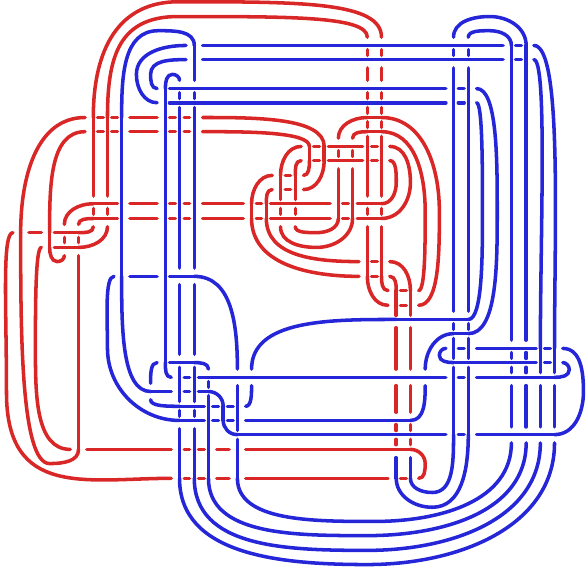}
\caption{A $180$-crossing \phard{} unknot diagram generated by our procedure, coloured in a way which highlights how it was constructed (and hints to why the diagram is indeed an unknot).}
\label{pic_180_unknot_coloured}
\end{center}    
\end{figure}

To answer \cref{qu_unknot_phard}, we combine this heuristic with a braid-doubling idea inspired by the unknot from~\cite[Figure~6.1]{Freedman_unknot}, pictured in Figure~\ref{pic_unknot_Freedman}, in order to produce an unknot instead of a composite knot.
This yields a new procedure to generate \phard{} diagrams of the unknot.
See Figure~\ref{pic_180_unknot_coloured} for an example of a $180$-crossing diagram of the unknot obtained using this method.

Interestingly, the \phard\ unknot diagrams that we generate appear to diverge from the usual empirical experience: constructing the knot exterior from these diagrams seems to give triangulations of the solid torus that are surprisingly hard to simplify even using all of \Regina{}'s powerful built-in simplification heuristics, thus providing strong candidates for Question~\ref{qu_tri_hard}.
Additional testing confirmed that the vast majority of these solid torus triangulations are \rehard{}.
This provides an initial answer to Questions~\ref{qu_tri_hard} and~\ref{qu_tri_gen}.

From this point, there are many ways to appropriately fill in such solid torus triangulations to obtain \rehard{} triangulations of $\Sp^3$ --
for example, gluing two copies of such a solid torus by swapping meridians and longitudes.
We discuss in Section~\ref{sec_hard_tri} various possible fillings and their efficacy in creating \rehard\ triangulations of $\Sp^3$.

\begin{figure}[htbp]
\begin{center}
\includegraphics[scale=1]{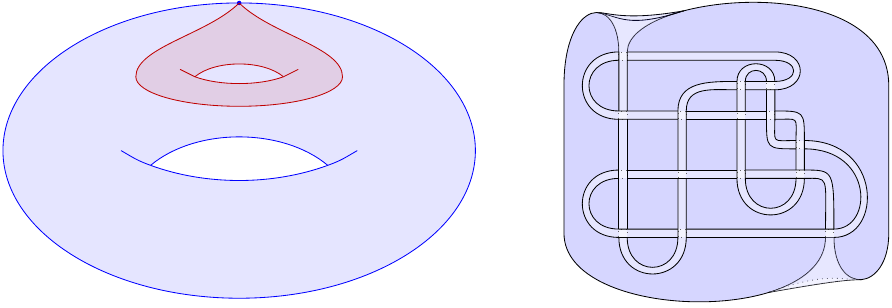}
\caption{Left: schematic of the socket.
Right: exterior of the knot $K15a61097$.
Using suitable gluings to ``plug in'' a copy of the knot exterior to each torus component of the socket yields triangulations of $\Sp^3$.}
\label{pic_comp_K15a61097}
\end{center}
\end{figure}

Remarkably, many of the \rehard\ solid torus triangulations exhibit a bottleneck, namely an edge cut of size $2$ or $4$ in the dual graph of their triangulation.
On one example that we never successfully simplified, this bottleneck corresponds to an embedded two-triangle torus such that cutting along it produces the two pieces pictured in \cref{pic_comp_K15a61097}.
One of these pieces is a triangulation of the topological space obtained by removing interiors of two unlinked solid tori from $\Sp^3$, and then pinching this space so that its two boundaries -- which are tori -- share a point (see left of \cref{pic_comp_K15a61097}).
We call this triangulation a \emphdef{socket}.
Astonishingly, despite all the modifications to the knot diagram and the triangulation, the other piece is a triangulation of the exterior of one of the prime knots which was randomly chosen to create the initial unknot diagram.
To the right of \cref{pic_comp_K15a61097} is the exterior of the knot $K15a61097$ from \SnapPy{}'s census up to $15$ crossings,\footnote{%
Throughout this paper, all names of this form refer to knots coming from the same census.}
as tabulated by Hoste and Thistlewhaite~\cite{Thistlethwaite_table}.

By appropriately gluing knot exteriors to the boundaries of the socket, an operation that we will call \emphdef{plugging} (see \cref{ssec_socket}), we can obtain various triangulations of $\Sp^3$ which are very frequently \rehard.
Plugging knot exteriors into a well-chosen socket turns out to be an incredibly fast and consistent method for producing \rehard{} triangulations of $\Sp^3$ whose size can be controlled.
The unsatisfactory part of this method is that the socket part will appear as a common subcomplex in all of these triangulations.

Finally, we certified that several of our $3$-sphere triangulations are \thard{2}, thus disproving the conjecture of Burton presented above~\cite[Conjecture 1]{Burton_Pachner_sphere}, and answering positively the existence part of Question~\ref{qu_tri_sphere} for \thard{2} triangulations of $\Sp^3$.

\subsection{Related works}\label{subs_related_works}

We briefly review some previous results which already gave partial answers to some of the questions stated above.

One can supplement the Reidemeister moves with moves other than the strand-pickup moves.
A notable example is the collection of non-local moves of Petronio and Zanellati~\cite{Petronio_moves} which, experimentally, seem to always monotonically simplify knot diagrams.
An instance with 120 crossings has been proven not to be monotonically simplifiable using only a subset $\{Z_1,Z_2,Z_3\}$ of their moves;
since this subset is powerful enough to encompass both Reidemeister and strand-pickup moves, this provides one example of a \phard{} diagram of the unknot.

There is also a list of $385$ \shard{} unknot diagrams (called ``really hard'' diagrams in~\cite{Applebaum_unknotting}), which arose as a byproduct of the work in~\cite{Applebaum_unknotting} using reinforcement learning to compute the unknotting number of knots.
These \shard{} diagrams are strong candidates to be \phard{}.
By passing these diagrams through exhaustive simplification using both Reidemeister and strand-pickup moves, we obtained $327$ distinct diagrams which are rigorously confirmed to be \phard{}
(some of the ``really hard'' diagrams were simplified to yield different diagrams which proved to be \phard{}).

Various other algorithms to handle knot simplification, not necessarily based on Reidemeister moves, have also been designed and implemented.
For example, very recently, Cantarella, Schumacher, and Shonkwiler~\cite{Cantarella_simplification} presented a new algorithmic idea for knot simplification relying on re-embedding the input knot to find a better diagram with which to work.
Their algorithm is implemented in~\cite{Knoodle} and appears to be very efficient on our hard diagrams.

\paragraph*{Organisation of the paper.}
In Section~\ref{sec_preliminaries}, we introduce or reintroduce the necessary definitions for this article as well as a brief presentation of the simplification algorithms of \Regina\ and \SnapPy.
In Section~\ref{sec_hard_knots}, we detail the procedures to obtain \phard{} knot diagrams.
In Section~\ref{sec_hard_tri}, we detail our procedures for obtaining tough and hard triangulations of $3$-manifolds.
In Appendix~\ref{app_pinched_desc}, we describe an elementary move on triangulations not detailed elsewhere in the literature.
In Appendix~\ref{app_hard_examples} we give a detailed presentation of our \thard{2} examples and some data about \thard{2} certification.

\section{Preliminaries}
\label{sec_preliminaries}

\subsection{Knot theory}

We present here some basic definitions of knot theory and refer to standard textbooks~\cite{Rolfsen_Knots,Burde_knot_book} for in-depth introductions to this topic.
Furthermore, we also briefly review the simplification algorithms of \Regina\ and \SnapPy. 

\paragraph*{Knots.} A \emphdef{knot} is an embedding of the circle $\Sp^1$ into $\Sp^3$, considered up to \emphdef{ambient isotopy}.
In other words, two knots $K_1$ and $K_2$ are \textbf{equivalent} if there exists a continuous family of homeomorphisms $i: \Sp^3 \times[0,1] \rightarrow \Sp^3$ such that $i (K_1,0) = K_2$ and $i(\cdot,1)$ is the identity.
Note that one can equivalently consider knots to be embeddings of $\Sp^1$ into $\R^3$ by stereographic projection of $\Sp^3$ using a point missed by the knot.
The \emphdef{unknot} (or \emphdef{trivial knot}) -- the simplest possible knot -- is, up to equivalence, the unique embedding of $S^1$ in $\mathbb{R}^3$ with image a triangle;
every other knot is termed \emphdef{non-trivial}.

A \emphdef{knot diagram} $\mathcal{D}$ is a $4$-regular planar graph embedded in $\Sp^2$, considered up to ambient isotopy of $\Sp^2$, such that each vertex (representing a crossing) carries the additional information of which strand lies above the other one.
Such a knot diagram can be obtained by any regular projection (projection on a plane where each image has at most $2$ pre-images) of a knot in $\R^3$.
In the other direction, one can reconstruct a knot from any of its diagrams.
By the Reidemeister theorem~\cite{AlexanderBriggs_KnottedCurves,Reidemeister_reide_th}, two knots $K_1$ and $K_2$ are equivalent if and only if one can transform a diagram of $K_1$ into a diagram of $K_2$ using Reidemeister moves (see Figure~\ref{fig:reidS3}). 
As before, we call a knot diagram $D$ \emphdef{\rhard{}} if every sequence of Reidemeister moves leading to a diagram with fewer crossings than $D$ must pass through a diagram with more crossings than $D$. 
A diagram is called \emphdef{\phard} if that property is verified when allowing, in addition, the descending strand pickup moves (see Figure~\ref{fig:strandPickup}).

The \emphdef{exterior} of the knot $K$ is the manifold (with boundary) $\Sp^3 \smallsetminus N(K)$, where $N(K)$ is an open tubular neighbourhood of $K$.
By the Gordon-Luecke theorem~\cite{Gordon_Luecke}, a knot is entirely characterised by its exterior.
In the occasions when we discuss ideal triangulations in \SnapPy, we also work with the distinct notion of the \emphdef{complement} of $K$, which is the non-compact manifold $\Sp^3 \smallsetminus K$.

\begin{figure}[htbp]
\begin{center}
\includegraphics[scale=1]{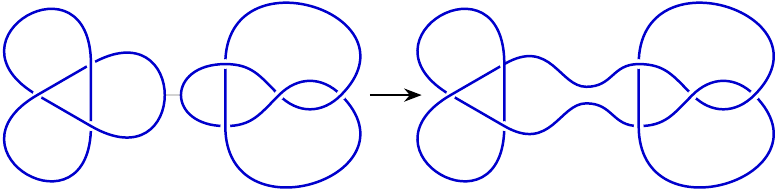}
\caption{A knot sum of the trefoil knot and the figure-eight knot.}
\label{pic_def_knotsum}
\end{center}
\end{figure}

At the level of diagrams\footnote{The formal definition in $\Sp^3$ requires first orienting the knots and then deciding whether to respect or not the orientations of the summands, leading to composite knots which are not necessarily equivalent.},
the \emphdef{knot sum} (or \emphdef{knot composition} or \emphdef{connected sum}) between two knots $K_1$ and  $K_2$, written $K_1 \KnotSum K_2$,
is obtained by first connecting their two diagrams by a simple arc $a$, and then replacing a small open arc around each endpoint of $a$ by two arcs flanking $a$ (see Figure~\ref{pic_def_knotsum}).
A knot is said to be \emphdef{prime} if it is non-trivial and cannot be obtained as a knot sum of two other non-trivial knots;
it is said to be \emphdef{composite} otherwise.

\begin{figure}[htbp]
\begin{center}
\includegraphics[scale=1]{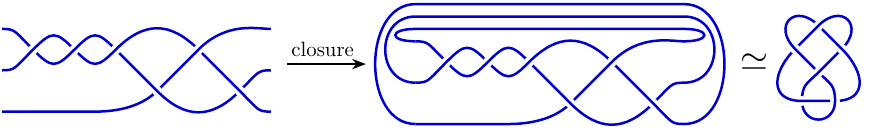}
\end{center}
\caption{A braid (left) whose braid word is $\sigma_1^3 \sigma_2 \sigma_1 \sigma_2$ and whose closure (middle) is the bowline knot $6_2$.}
\label{pic_def_braid}
\end{figure}

\paragraph*{Braids.} Intuitively, an \emphdef{$n$-braid} is the equivalence class under ambient isotopy of $n$ unknotted paths attached to two parallel lines (see the left of Figure~\ref{pic_def_braid} for an example of a $3$-braid).
Formally an $n$-braid can be defined as the ambient isotopy class in $\R^2 \times [0,1]$ of $n$ disjoint paths $P = \{ p_1, ... p_n \}$ joining $\{(x,0,0) \in \R^3 | x \in \{ 1,...,n\} \}$ to $\{(x,0,1) \in \R^3 | x \in \{ 1,...,n\} \}$ such that for all $z \in [0,1], i \in \{1, ..., n\}$, $|\R^2 \times \{z\} \cap p_i|=1$ (this last condition enforces that these paths are ``unknotted''). 

One can put a group structure on the set of $n$-braids by concatenating them (see~\cite{Kasel_braid_group} for more information on this).
The $n$-braid $\sigma_i$ for $1 \leq i < n$ is the braid made of $n$ vertical strands except for the strands starting in positions $i$ and $i+1$ which finish in positions $i+1$ and $i$ respectively, and do so by crossing only once in the linear projection on $\R \times \{1\} \times \R$;
the braid $\sigma_i^{-1}$ is the same but with the other crossing.
The collection of $n$-braids $\sigma_1, ..., \sigma_{n-1}$ generate the $n$-braid group, so that any braid can be encoded by a (non-unique) word in these generators, called a \emphdef{braid word}.
Braids and knots share a deep connection.
Indeed, Alexander's theorem~\cite{Alexander_th_braid} ensures that every knot can be represented as the closure (identification of endpoints and starting points with the same $x$ coordinate in the formal definition) of at least one braid, as pictured in Figure~\ref{pic_def_braid}.

\paragraph*{Simplification algorithms.} As of version 7.4.1\footnote{\label{ftnt_version} This is the latest version released at the time of writing of this paper.}, \Regina\ offers $3$ methods to simplify knot diagrams~\cite[regina::Link]{Regina_doc}.
The first one is \twrfont{simplifyToLocalMinimum()} which is a greedy algorithm searching and performing any possible RI or RII move to decrease the total number of crossings in the diagram, until no further such moves are available.
The second one, \twrfont{simplify()}, combines \twrfont{simplifyToLocalMinimum()} with random RIII moves in order to offer a chance to escape a non-global local minimum of the number of crossings.
Finally, the most powerful method is \twrfont{simplifyExhaustive()}, which has an additional \twrfont{height} argument and proceeds by exhaustively enumerating all possible diagrams that can be obtained from the input using Reidemeister moves while allowing \twrfont{height} excess crossings.
Since the number of diagrams that can be reached grows exponentially with \twrfont{height}, this latter algorithm may be slow.
Note that an \rhard{} diagram can be simplified by neither \twrfont{simplifyToLocalMinimum()} nor \twrfont{simplify()}.
Only \twrfont{simplifyExhaustive()} with \twrfont{height} high enough is able to simplify such a diagram, while failure to simplify an input with \twrfont{height=0} is a certificate for \rhard{}ness.

Version 3.3.2\textsuperscript{\ref{ftnt_version}} of \SnapPy\ provides one method, \twrfont{simplify()}~\cite{SnapPy_doc} with several strategies, called modes, given as options.
The simplest mode, \twrfont{basic}, is the same as \twrfont{simplifyToLocalMinimum()} from \Regina.
The second, \twrfont{level}, is similar to \twrfont{simplify()} from \Regina: it applies random RIII moves and tries to apply the \twrfont{basic} simplification, until a limit on the number of consecutive RIII moves without any simplification is reached.
The \twrfont{pickup} mode applies as many descending strand-pickup moves as possible.
Finally, the \twrfont{global} mode is the combination of the \twrfont{level} and \twrfont{pickup} modes.
Any \rhard{} diagram cannot be simplified by the \twrfont{basic} or \twrfont{level} modes of \twrfont{simplify()}, but might be simplified by its \twrfont{global} mode;
indeed, the \twrfont{global} mode successfully simplifies almost every known hard diagram prior to this paper.
However, a \phard{} diagram cannot be simplified by the \twrfont{global} mode of \twrfont{simplify()}.

\subsection{\texorpdfstring{$3$}{3}-manifolds}

We present here some basic definitions of $3$-dimensional topology, and we refer to~\cite{Schultens_intro_3manifolds} for a more detailed introduction.
In addition, we also briefly present the simplification algorithms of \Regina\ and \SnapPy\ for triangulations.

The \emphdef{3-sphere} $\Sp^3$ is the $3$-manifold homeomorphic to the unit sphere in $\R^4$.
The \emphdef{solid torus} $\mathbb{T}$ is a ``filled'' torus; in other words, this is the $3$-manifold $\Sp^1 \times \mathbb{D}_2$, where $\mathbb{D}_2$ is a disc.

\paragraph*{Triangulations.}
A $3$-manifold (possibly with boundary) is a topological space such that each point admits a neighbourhood homeomorphic to $\R^3$ or $\{(x,y,z) \in \R^3 | z \geq 0 \}$.
A \emphdef{triangulation} $\T$ is a finite set of $|\T|$ tetrahedra, each of whose faces may be affinely identified with another one.
The face identifications imply that edges and vertices of tetrahedra are also identified together; the resulting equivalence classes of identifications are called the \emphdef{edges} and \emphdef{vertices} of the triangulation.
The \emphdef{boundary} of $\T$ is the set of faces which are not identified with any other one. An edge, or a vertex, is called \emphdef{internal} if it does not belong to a face on the boundary and is \emphdef{boundary} otherwise.

\begin{figure}[htbp]
\begin{center}
\includegraphics[scale=1]{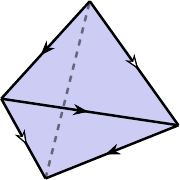}
\caption{A one-tetrahedron triangulation of the solid torus, constructed by gluing the two back faces in such a way that edges marked by matching arrowheads become identified together.}
\label{pic_1t_solid_torus}
\end{center}
\end{figure}

Note that in this definition, faces within the same tetrahedron may be identified, such as in the $1$-tetrahedron triangulation of the solid torus pictured in Figure~\ref{pic_1t_solid_torus}.
This triangulation has $1$ vertex and $3$ edges which are all boundary.

The \emphdef{$1$-skeleton} of a triangulation is the graph induced by its vertices and edges.
The \emphdef{dual graph} of a triangulation $\T$ is the graph whose vertices are the tetrahedra of $\T$, and where each face identification between two (not necessarily distinct) tetrahedra is represented by exactly one edge between the corresponding vertices of the graph.

A point $p$ in a triangulation $\T$ is called \emphdef{non-singular} if it has a small regular neighbourhood whose frontier is a $2$-sphere if $p$ is internal or a disc otherwise.
If $p$ is a vertex of $\T$, the frontier of such a neighbourhood of $p$ is called its \emphdef{link}.
In this paper we will only consider triangulations where no edge is identified with itself in reverse, which ensures that points in the interior of edges are non-singular.
Note that points in the interior of tetrahedra and of triangles are necessarily non-singular, and hence this condition may only fail at vertices of the triangulation.
If all vertices of $\T$ are non-singular, the topological space induced by $\T$ is a $3$-manifold, and we call this a \emphdef{$3$-manifold triangulation}.
Vertices of $\T$ whose link is a closed surface other than the $2$-sphere are called \emphdef{ideal vertices}, and a triangulation containing ideal vertices is called \emphdef{ideal triangulation}.
A vertex whose link is a surface with boundary, other than the disc, is called \emphdef{invalid};
such vertices only appear rarely in this paper.
Triangulations in this paper are $3$-manifold triangulations, unless stated otherwise.
For technical reasons, \SnapPy\ uses ideal triangulations for most of its algorithms; in particular, \SnapPy\ represents knot complements using $1$-vertex ideal triangulations.

The \emphdef{Pachner graph} $\pachner(\manifold)$ of a $3$-manifold $M$ is the infinite graph whose vertices are triangulations of $M$, considered up to combinatorial isomorphism, connected by an edge if and only if they differ by one Pachner move.
Recall that the Pachner move theorem states that two $3$-manifold triangulations represent homeomorphic $3$-manifolds if and only if they can be connected by a finite sequence of Pachner moves (see Figure~\ref{pic_pachner_def}).
In other words, $\pachner(M)$ is always connected.
When restricted to $1$-vertex triangulations with at least two tetrahedra, it was independently proven by Matveev~\cite{book_Matveev} and Piergallini~\cite{Piergallini_pachner_eq} that $2$--$3$ and $3$--$2$ moves are enough to enforce the connectivity of this \emphdef{restricted Pachner graph};
following \cite{Burton_Pachner_sphere}, we denote the restricted Pachner graph by \emphdef{$\pachner_1(\manifold)$}.
Furthermore, we denote by \emphdef{$\pachner_1^h(\manifold)$} the finite subgraph of $\pachner_1(\manifold)$ obtained by further restricting to triangulations with at most $h$ tetrahedra.
We call a triangulation $\T$ of a manifold $\manifold$ which admits a triangulation with fewer tetrahedra than $\T$, \emphdef{\thard{k}} if $\T$ lies in a component of $\pachner_1^{(|\T|+k)}(\manifold)$ which contains no triangulation with fewer tetrahedra than $\T$;
note that this equivalent to the definition of \thard{k}ness stated in \cref{sec_intro}.

\begin{figure}[htbp]
\begin{center}
\includegraphics[scale=1]{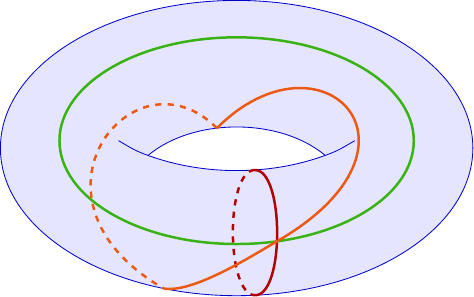}
\caption{A solid torus embedded (in a standard manner) in $\Sp^3$.
Using our convention, where we view the solid torus as the exterior of the unknot, the red curve is its longitude, and the orange and green curves are meridians.}
\label{pic_def_long_mer}
\end{center}
\end{figure}

Let $C$ be the exterior of a knot $K$;
equivalently, $C$ is the complement of the interior of the solid torus given by a tubular neighbourhood of $K$ in $\Sp^3$.
The \emphdef{longitude} of $C$ is the non-contractible curve on $\partial C$ with null-homology in $C$ (all curves here are considered up to homotopy, see \cite{Hatcher_algebraic_topology} for an introduction to homotopy and homology).
In other words, this is the only non-contractible curve on $\partial C$ which is the boundary of a surface in $C$ (such a surface is a \emph{Seifert surface} for $K$).
For such a knot exterior $C$, there is a way to attach a solid torus $\mathbb{T}_0$ to $\partial C$ to recover $\Sp^3$ (if the knot is non-trivial this way is unique~\cite{Gordon_Luecke}):
it is done by identifying a curve $\gamma \subset \partial C$ with non-zero homology with the unique non-contractible curve on $\partial \T_0$ which bounds a disc in $\mathbb{T}_0$.
Such a curve $\gamma$ is called a \emphdef{meridian} of $C$.
In particular, since the solid torus is the exterior of the unknot, the above definitions fix the convention that we use throughout this paper for the meridian and longitude of a solid torus\footnote{This convention is consistent with \Regina's \twrfont{meridian()} function.
However, be aware that this is \emph{not} consistent with the common convention that the ``meridian'' of a solid torus $\T$ is the non-contractible curve on $\partial\T$ which bounds a disc in $\T$.}.
See Figure~\ref{pic_def_long_mer} for examples of longitudes and meridians.

\paragraph*{Simplification algorithms.}
In this paper, we will mainly focus on triangulations of $\Sp^3$ in Section~\ref{sec_hard_tri}.
Hence, we will discuss mostly \Regina{}'s algorithms, since \SnapPy's algorithms on triangulations are tailored for ideal triangulations of $3$-manifolds, typically with torus and/or Klein bottle boundary components.
\Regina{}'s main function for simplifying $3$-manifold triangulations is the \twrfont{simplify()} routine of the \twrfont{Triangulation<3>} class;
for triangulations where the heuristics used in \twrfont{simplify()} get stuck, there is also the slower \twrfont{simplifyExhaustive()} routine.
The source code of \Regina\ is very well documented and explained, the online documentation~\cite[regina::Triangulation$<$3$>$]{Regina_doc} provides a summary of the following functions, and~\cite{Burton_heuristics} presents in detail the main function \twrfont{simplify()} up to some slight differences that we will discuss here.
For the sake of completeness, we present here a rough summary of the algorithms and moves behind these functions, and refer to~\cite{Burton_heuristics} and \Regina{}'s source code for details.
We also emphasise that most of the moves presented need to satisfy additional constraints to be performed without modifying the $3$-manifolds represented by the triangulation; we do not spell out these additional requirements here. 

\begin{figure}[htbp]
\begin{center}
\includegraphics[scale=1]{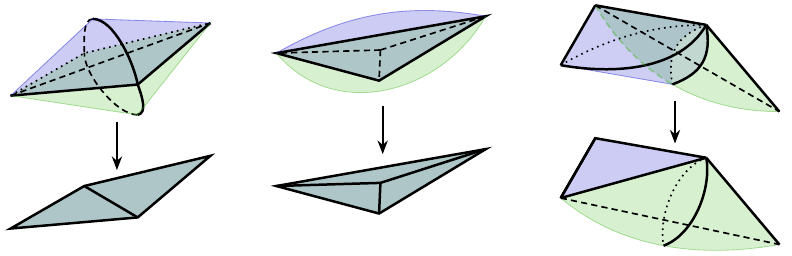}
\caption{Left: $2$--$0$ edge move. Middle: $2$--$0$ vertex move. Right: $2$--$1$ edge move.}
\label{pic_20_21_moves}
\end{center}
\end{figure}

\begin{figure}[htbp]
\begin{center}
\includegraphics[scale=1]{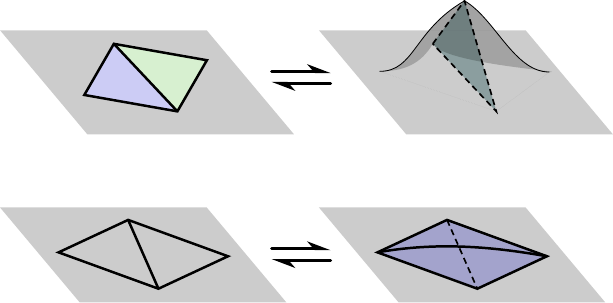}
\caption{Top: a book closing move on two boundary triangles sharing an edge, and its inverse book opening move.
Bottom: from left to right, a layering move;
right to left, one example of shelling move.}
\label{pic_bdr_moves}
\end{center}
\end{figure}

The \twrfont{simplify()} function first checks if the triangulation can be trivially reduced by calling \twrfont{simplifyToLocalMinimum()}.
The function \twrfont{simplifyToLocalMinimum()} tries to reduce the number of tetrahedra in the triangulation monotonically by using any move reducing the number of tetrahedra.
Those moves are the Pachner move $3$--$2$, \emphdef{$2$--$0$ edge move}, \emphdef{$2$--$0$ vertex move}, \emphdef{$2$--$1$} and \emphdef{boundary shelling moves}.
The $2$--$0$ edge and vertex moves pictured in Figure~\ref{pic_20_21_moves} flatten two tetrahedra which surround an edge or vertex, respectively.
The \emphdef{$2$--$1$} flattens a tetrahedron featuring a face identified to a conical face from a second tetrahedron enclosing one of its edges, as illustrated on the right of Figure~\ref{pic_20_21_moves}.
Finally, the boundary shelling moves remove tetrahedra with at least one face on the boundary; an example where two faces lie on the boundary is pictured in Figure~\ref{pic_bdr_moves}.
This function brings the triangulation to a local minimum on the number of tetrahedra. 

After arriving at a local minimum, \twrfont{simplify()} seeks to reduce the number of vertices in the triangulation.
Indeed, it has been shown that several computations on $3$-manifold triangulations run faster if the triangulation has only one vertex; for example, \Regina{}'s~\cite{Regina} algorithms for unknot recognition~\cite{Burton_experimental_poly} and other problems exploit heuristics which are specialised for $1$-vertex triangulations.
This is done by calling the function \twrfont{minimiseVertices()}, which itself first calls \twrfont{minimiseBoundary()}.
This part is slightly different of what is presented in \cite{Burton_heuristics}; in particular, the \emph{pinch edge move} is not defined there.

The function \twrfont{minimiseBoundary()} ensures that the boundary contains the smallest possible number of triangles, and hence also the smallest possible number of vertices, by performing \emphdef{book closing moves} which identify two triangles on the boundary which share an edge.
To ensure that such a move can be performed, it is sometimes necessary to first perform a \emphdef{layering move}, which adds a tetrahedron on top of two triangles sharing an edge, hence flipping the upper edge, as shown in Figure~\ref{pic_bdr_moves}.
Thus, the boundary minimisation can sometimes increase the number of tetrahedra.

\begin{figure}[htbp]
\begin{center}
\includegraphics[scale=1]{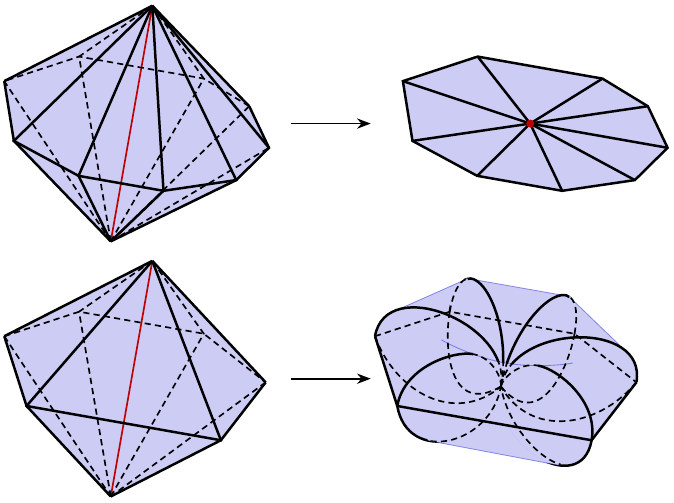}
\caption{Top: a collapse edge move on the red edge $e$, flattening all tetrahedra incident to $e$.
Bottom: pinch edge move on the red edge.}
\label{pic_def_edgecol}
\end{center}
\end{figure}

Once the boundary has been minimised, all that remains for the \twrfont{minimiseVertices()} function is to minimise the number of internal vertices.
For this, the function first tries to apply collapse edge moves, but falls back on pinch edge moves whenever necessary.
The \emphdef{collapse edge} move contracts an edge to a point by flattening every tetrahedron incident to it, as pictured in Figure~\ref{pic_def_edgecol}.
The \emphdef{pinch edge} move identifies the endpoints of an edge, but without flattening the incident tetrahedra.
This latter move is performed by adding a certain two-tetrahedron gadget (first used by Jeff Weeks in the SnapPea kernel) near the edge, thereby increasing the total number of tetrahedra.
Both moves reduce the number of vertices by one, but the collapse edge move is preferred precisely because it does not increase the number of tetrahedra.
The pinch edge move is not defined in~\cite{Burton_heuristics}, and to our knowledge it has not been explained in detail elsewhere in the literature either, so we present these details in Appendix~\ref{app_pinched_desc}.
In the context of this paper, most of the triangulations that we work with are already $1$-vertex, so calling \twrfont{minimiseVertices()} does nothing.

\begin{figure}[htbp]
\begin{center}
\includegraphics[scale=1]{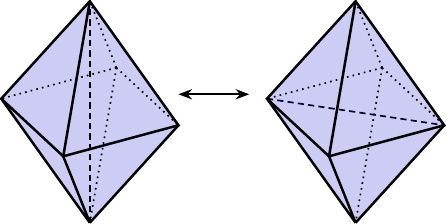}
\caption{The $4$--$4$ move.}
\label{pic_def_44}
\end{center}
\end{figure}

Once these two preliminary steps are done, \twrfont{simplify()} starts a loop (L) performing random $4$--$4$ moves and trying to simplify the obtained triangulation by calling \twrfont{simplifyToLocalMinimum()}.
The \emphdef{$4$--$4$ move} is a combination of a $2$--$3$ move followed by a $3$--$2$ on an edge shared by $4$ distinct tetrahedra as pictured in Figure~\ref{pic_def_44}.
The total number of attempted $4$--$4$ moves is capped by a value which is dynamically calculated as $5$ times the number of available $4$--$4$ moves in any triangulation encountered during the loop.

If the loop fails to obtain a triangulation with fewer tetrahedra, book opening moves are performed on the boundary and \twrfont{simplifyToLocalMinimum()} is called in case this move allows any simplification.
In case of failure, the book opening moves are reversed, and instead the function tries to perform book closing moves.
If such a move is performed, all steps starting from the loop (L) are repeated; otherwise the function ends.

Finally, the \twrfont{simplifyExhaustive()} function, in a similar way to the knot case, starts from an input triangulation $\T$, and exhaustively searches either the entire Pachner graph, or a finite \emphdef{$h$-truncated} subgraph defined by restricting the Pachner graph to triangulations of size $|\T|+h$, where $h$ is a non-negative integer specified by the function's \twrfont{height} parameter.
It performs this search until an eventual triangulation with fewer tetrahedra than the initial one is reached, in which case it runs \twrfont{simplify()} on the triangulation; otherwise it fails and do nothing.
Note that this function stores the entire subgraph of the Pachner graph which it has explored, and hence can be particularly memory-demanding and time-consuming, since the size of the Pachner graph grows rapidly (although we do not know the exact growth rate) with the number of tetrahedra.
Furthermore, remark that if a triangulation is \thard{h}, the $h$-truncated Pachner graph will be disconnected, and \twrfont{simplifyExhaustive()} called with \twrfont{height} $\leq h$ will fail to simplify the input triangulation.

The next release of \Regina\ (version~8.0) is also expected to include a new \twrfont{simplifyUpDown()} function for attempting to simplify $3$-manifold triangulations that are unusually difficult, such as some of the new examples that we present in this paper.
This new simplification routine adapts ideas used in \SnapPy's \twrfont{randomize()} routine, as well as the \twrfont{simplifyUpDown()} routine for $4$-manifold triangulations which is already available in \Regina.
In detail, the new function proceeds by performing a series of ``rounds'' of \emphdef{up-down simplification}.
Each round consists of an ``up'' sequence given by attempting some number $c$ of consecutive random 2-3 moves, followed by a ``down'' sequence which first attempts simplification using only $2$--$0$ vertex, $2$--$0$ edge, $2$--$1$ edge and $4$--$4$ moves (in particular, no $3$--$2$ moves, to avoid directly undoing the ``up'' sequence), and then tries the \twrfont{simplify()} function.
The number $c$ of attempted 2-3 moves begins at $1$, and six rounds are attempted with a fixed $c$ before doubling its value, up to some maximum value specified by the \twrfont{simplifyUpDown()} function's \twrfont{max23} parameter.
Triangulations repetitively resisting both \twrfont{simplify()} and \twrfont{simplifyUpDown()} with the standard value, $128$, of parameter \twrfont{max23} will be called \emphdef{\vrehard{}}.

\section{Hard knot diagrams}
\label{sec_hard_knots}

In this section, we give a detailed description of \cref{meth_compo,meth_unknot}, which we use to degenerate \phard{} diagrams of composite knots and of the unknot, respectively.
We also provide an illustrated example for each of them, and discuss their experimental running time in practice.

\subsection{Hard diagrams of composite knots}

On a high level, Procedure~\ref{meth_compo} builds a diagram of a composite knot by cleverly joining two overlayed braids.
Then, it looks for a local minimum in the number of crossings by using \SnapPy's global simplification algorithm, and repeats the construction until a non-global local minimum is reached.

\Cref{meth_compo} is described as a series of high-level steps.
We elaborate on the details of each step in the subsequent exposition.

\begin{figure}[htbp]
\begin{center}
\includegraphics[scale=1]{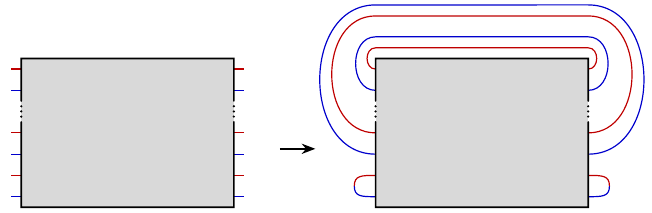}
\caption{General schematic for turning the braid $\beta$ made of $\beta_0$ (blue) overlapped onto $\beta_1$ (red) into a diagram of $K_0 \KnotSum K_1$.}
\label{pic_scheme_compo}
\end{center}
\end{figure}

\begin{method}\label{meth_compo} To obtain a \phard{ knot diagram}:
\begin{enumerate}[(1)]
\item \label{stp_compo_start} Randomly pick two non-trivial knots $K_0$ and $K_1$.
\item Construct braid words $\beta_0$ and $\beta_1$ for $K_0$ and $K_1$, respectively.
\item \label{stp_compo_overlap} Compute a new braid word $\beta$ obtained by overlaying $\beta_1$ on top of $\beta_0$, with their strands interleaved.
\item Obtain a diagram $D$ of the composite knot $K_0 \KnotSum K_1$ by closing up the braid $\beta$ in the manner shown in Figure~\ref{pic_scheme_compo}.
\item \label{stp_compo_simp} Apply the \twrfont{global} mode of \SnapPy's \twrfont{simplify()} on $D$:
\begin{itemize}
\item If $D$ has too few crossings: restart from Step~\ref{stp_compo_start}.
\item If $D$ was simplified: repeat Step~\ref{stp_compo_simp}.
\item Otherwise: Exhaustively try all possible RIII moves to look for a simplification (strand-pickup move or Reidemeister moves reducing the number of crossings):
\begin{itemize}
\item If $D$ was simplified this way, repeat Step~\ref{stp_compo_simp}.
\item Otherwise, it is \phard{}.
\textbf{Terminate with output $D$}.
\end{itemize}
\end{itemize}
\end{enumerate}
\end{method}

\begin{figure}[htbp]
\begin{center}
\includegraphics[scale=1]{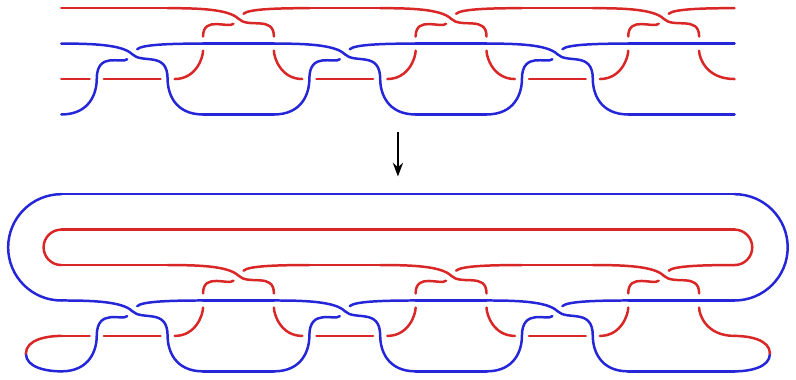}
\caption{Closure in the manner of Figure~\ref{pic_scheme_compo}, applied to the braid obtained by overlaying two copies of the braid $\sigma_1^3$.
The resulting braid word is $(\sigma_3^{-1} \sigma_2 \sigma_3 \sigma_2 \sigma_1 \sigma_2^{-1})^3$.
This yields an obfuscated diagram of the composite of two trefoil knots.}
\label{pic_compo_ex}
\end{center}
\end{figure}

For Step~\ref{stp_compo_start}, we randomly select two prime knots from \SnapPy's census of prime knots with $15$ crossings or less.
The overlapping and interleaving of Step~\ref{stp_compo_overlap} is illustrated on the top of Figure~\ref{pic_compo_ex} on two braids, each corresponding to the trefoil knot.
The result of the closure described in Figure~\ref{pic_scheme_compo} on this braid is displayed on the bottom of Figure~\ref{pic_compo_ex}.
One can observe there that the resulting diagram is, in effect, obtained from a diagram of $K_0 \KnotSum K_1$ where the composition is clearly visible by ``folding'' $K_0$ on top of $K_1$; compare for example the left of \cref{pic_unknot_Freedman_bis,pic_compo_ex}.

In Step~\ref{stp_compo_overlap}, the overlay of $\beta_1$ on top of $\beta_0$, with strands interleaved, is obtained by first alternating between the letters of $\beta_0$ and $\beta_1$, and then replacing:

\begin{equation}\label{eq_overlap}
\left\lbrace
\begin{array}{cl}
\sigma_i^{\varepsilon_i}  \text{ by } & \sigma_{2i}\sigma_{2i-1}^{\varepsilon_i}\sigma_{2i}^{-1} \text{ if } \sigma_i^{\varepsilon_i} \text{ was a letter of }\beta_0 \\
\sigma_i^{\varepsilon_i}  \text{ by } & \sigma_{2i+1}^{-1}\sigma_{2i}^{\varepsilon_i}\sigma_{2i+1} \text{ if } \sigma_i^{\varepsilon_i} \text{ was a letter of }\beta_1  
\end{array}
\right.
\end{equation}

Indeed, strand $i$ of $\beta_0$ (resp. $\beta_1$) becomes strand $2i-1$ (resp. $2i$) of the new braid, and to perform the exchange $\sigma_i^{\varepsilon_i}$ for $\varepsilon_i \in \{ -1,1 \}$, the strand has to first go below (resp. above) the interleaved strand of $\beta_1$ (resp. $\beta_0$), and the outgoing strand needs to cross again the interleaved strand in the same manner after the exchange.

For the restart condition of Step~\ref{stp_compo_simp}, the threshold for ``too few crossings'' was chosen to be $1.25$ times the total number of crossings of $K_0$ and $K_1$.
The idea is that overlapping a strand on the other one the way we did should increase the number of crossings by a lot.
If the diagram has too few crossings after the simplification step, the chances for it to be \phard{} are too low, and hence we prefer to start again.

In Step~\ref{stp_compo_simp}, applying \SnapPy's global simplification algorithm yields a diagram which can be considered \shard{} because it already survived one or several simplification attempts with many crossings remaining.
Such diagrams are candidates to be \phard\ (but \phard{}ness is not guaranteed, since \SnapPy's simplification is randomised).
The exhaustive search then certifies that the diagram is indeed \phard{} and \rhard{}.

\begin{figure}[htbp]
\centering
\includegraphics[scale=0.8]{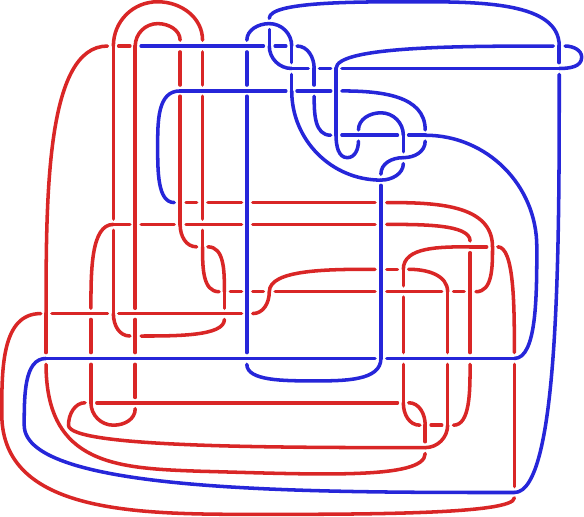}
\caption{A $70$-crossing \phard\ composite knot diagram generated by our procedure, coloured in a way which highlights how it was constructed.}
\label{pic_70_composite_coloured}
\end{figure}

It is reasonable to expect that a candidate is much more likely to be \phard\ if it survives several repetitions of \SnapPy's simplification.
Our experiments confirm that, in practice, the success rate of the certification step does indeed improve with more repetitions: from $40\%$ ($1$ repetition) we jump to around $75\%$ ($3$ repetitions) or $90\%$ ($7$ repetitions) on our sample.
See \cref{pic_70_composite_coloured} for an example of a \phard\ composite knot with $70$ crossings obtained using Procedure~\ref{meth_compo}.

In practice, Procedure~\ref{meth_compo} terminates after testing an average of $21.705$ diagrams with a standard deviation of $18.725$.
On average, this amounts to a few seconds of walltime to generate each \phard\ diagram, when run in parallel with $10$ threads using $5$ simplification repetitions.
Procedure~\ref{meth_compo} and its results constitute a positive answer to Questions~\ref{qu_phard} and~\ref{qu_gen_phard}.

\subsection{Hard diagrams of the unknot}

\begin{figure}[htbp]
\begin{center}
\includegraphics[scale=1]{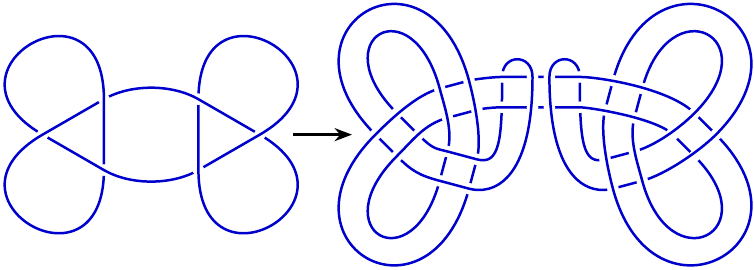}
\caption{A diagram of the unknot constructed similarly to \cref{pic_unknot_Freedman}, but using two trefoil knots of the same chirality.}
\label{pic_unknot_Freedman_bis}
\end{center}
\end{figure}

In \cite[Figure 6.1]{Freedman_unknot}, Freedman, He, and Wang present a picture of an unknotted knot diagram.
From this picture, one can deduce an easy-to-implement method to get a diagram of the unknot from any standard diagram of a composite knot; see Figure~\ref{pic_unknot_Freedman_bis} for a visual description of it.
First, double each arc of the diagram by picking a side and then drawing a strand which follows the knot on the chosen side and also mimics the over- and under-crossings (this creates a \emph{blackboard framing} of the diagram).
Then, remove one of the two pairs of arcs stemming from the connecting strands which connect the two knot components in the initial diagram, and replace it by two strands biting around the other doubled pair. 

One can see on the right of Figure~\ref{pic_unknot_Freedman_bis} that the diagram obtained this way is a diagram of the unknot: one can untangle the whole diagram by passing the biting arc above one of the ``knobs'' (a part of the diagram stemming from one of the initial knot components) and then repetitively performing RII moves.
Formally, it defines a disc whose boundary is the knot, hence proving it is the unknot.
The disc follows the parallel arcs except at the two biting points where this process creates two self-intersections.
They can be resolved: one can define for both self-intersections a sphere $S$ enclosing a doubled component and containing a disc $D$ which contains the self-intersection, and replace $D$ by $S \smallsetminus D$.

\begin{figure}[htbp]
\begin{center}
\includegraphics[scale=1]{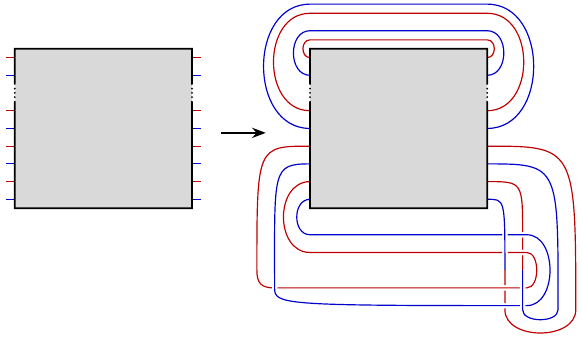}
\caption{General schematic for turning the braid $\delta$ into a diagram of the unknot.}
\label{pic_scheme_unknot}
\end{center}
\end{figure}

We combine this idea with Procedure~\ref{meth_compo}.
We start the same way by computing the braid words of two randomly chosen knots, but then we double them before overlaying and interleaving the braids.
Then, we perform the construction from Figure~\ref{pic_unknot_Freedman_bis}, except that the connecting scheme is a bit more complex; we illustrate our scheme in Figure~\ref{pic_scheme_unknot}.
Then we proceed as before: we search for a local minimum of the number of crossings using \SnapPy's simplification and certify the \phard{}ness of the diagram using an exhaustive search of the RIII moves when a serious candidate is considered.

\begin{method}\label{meth_unknot} To obtain a \phard{ knot diagram} of the unknot:
\begin{enumerate}[(1)]
\item \label{stp_unknot_start} Randomly pick two non-trivial knots $K_0$ and $K_1$.
\item Construct braid words $\beta_0$ and $\beta_1$ for $K_0$ and $K_1$, respectively.
\item \label{stp_unknot_double} Double the strands $\beta_0$ and $\beta_1$ to obtain the ``doubled'' braid words $\delta_0$ and $\delta_1$ respectively.
\item \label{stp_unknot_overlap} Compute a new braid word $\delta$ obtained by overlaying $\delta_1$ on top of $\delta_0$, with their strands interleaved.
\item Obtain a diagram $D$ of the unknot by closing up the braid $\delta$ in the manner shown in Figure~\ref{pic_scheme_unknot}.
\item \label{stp_unknot_simp} Apply the \twrfont{global} mode of \SnapPy's \twrfont{simplify()} on $D$:
\begin{itemize}
\item If $D$ is trivial: restart from Step~\ref{stp_unknot_start}.
\item If $D$ was simplified: repeat Step~\ref{stp_unknot_simp}.
\item Otherwise: Exhaustively try all possible RIII moves to look for a simplification (strand-pickup move or Reidemeister moves reducing the number of crossings):
\begin{itemize}
\item If $D$ was simplified this way, repeat Step~\ref{stp_unknot_simp}.
\item Otherwise, $D$ is \phard{}.
\textbf{Terminate with output $D$}.
\end{itemize}
\end{itemize}
\end{enumerate}
\end{method}

\begin{figure}[htbp]
\begin{center}
\includegraphics[scale=1]{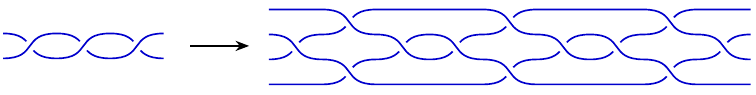}
\caption{Doubling of the braid $\sigma_1^3$.
The resulting braid word is $(\sigma_2 \sigma_1 \sigma_3 \sigma_2)^3$.}
\label{pic_ex_doubling}
\end{center}
\end{figure}

As for Procedure~\ref{meth_compo}, the random knots of Step~\ref{stp_unknot_start} are chosen from \SnapPy's census of prime knots with $15$ crossings or less.
In Step~\ref{stp_unknot_double}, for $\beta_i = \prod_j \sigma_j^{\varepsilon_j}$ where each $\varepsilon_j\in\{1,-1\}$, we have $\delta_i = \prod_j \left( \sigma_{2j}^{\varepsilon_j} \sigma_{2j-1}^{\varepsilon_j} \sigma_{2j+1}^{\varepsilon_j} \sigma_{2j}^{\varepsilon_j} \right)$.
See Figure~\ref{pic_ex_doubling} for the double of $\sigma_1^3$.

\begin{figure}[htbp]
\begin{center}
\includegraphics[scale=1]{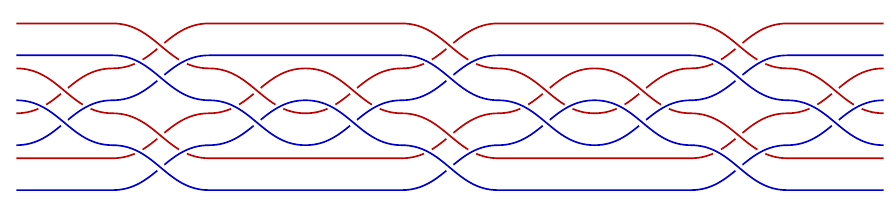}
\caption{Overlay of two copies of the doubled braid obtained in Figure~\ref{pic_ex_doubling}.}
\label{pic_ex_over_double}
\end{center}
\end{figure}

Concerning the formula for the Step~\ref{stp_unknot_overlap} of Procedure~\ref{meth_unknot}, it is the same as in Step~\ref{stp_compo_overlap} of Procedure~\ref{meth_compo}, (recall Equation~(\ref{eq_overlap})); see Figure~\ref{pic_ex_over_double} for the overlaying obtained by two copies of the doubled version of $\sigma_1^3$. 

Again, one can observe there that the resulting diagram is, in effect, obtained by folding one side of the doubled diagram of Figure~\ref{pic_unknot_Freedman_bis} over the other one.
Compare for example the left of Figure~\ref{pic_unknot_Freedman_bis} and Figure~\ref{pic_ex_over_double}.

\begin{figure}[htbp]
\begin{center}
\includegraphics[scale=0.9]{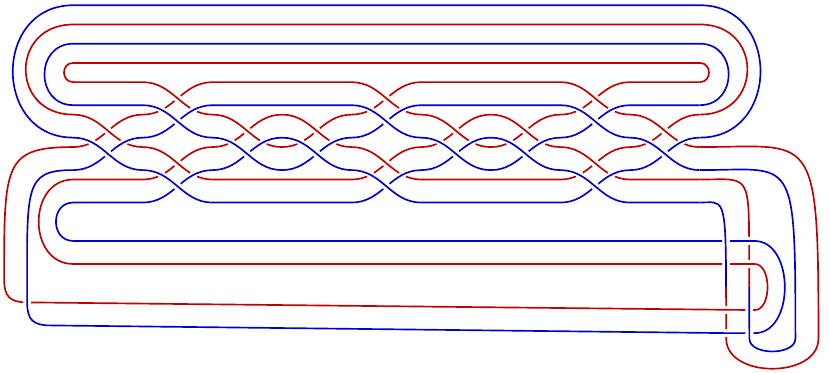}
\caption{Closure of the doubled braid of Figure~\ref{pic_ex_doubling} in the manner of Figure~\ref{pic_scheme_unknot}.}
\label{pic_ex_double_close}
\end{center}
\end{figure}

\begin{figure}[htbp]
\begin{center} 
\includegraphics[scale = 0.7]{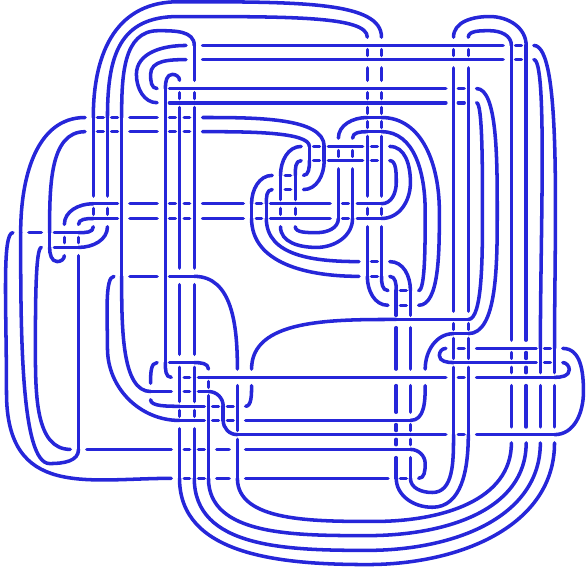}
\includegraphics[scale=0.7]{unknot180Split.pdf}
\caption{Left: a $180$-crossing \phard\ unknot diagram generated by our procedure.
Right: a colouring of this diagram which highlights how it was constructed.
This is the same diagram as we previously showed in \cref{pic_180_unknot_coloured}.}
\label{pic_180_unknot}
\end{center}    
\end{figure}

Now that we have detailed our construction, we show again the $180$-crossing diagrams of the unknot presented in Section~\ref{sec_intro} in Figure~\ref{pic_180_unknot}.
This diagram can be reconstructed in \Regina~\cite{Regina} from the following knot/link signature\footnote{%
We use \emph{first-generation} knot/link signatures and isomorphism signatures throughout this paper.
\Regina~8.0 will include new second-generation signatures which are more efficient.}: \texttt{\seqsplit{-c0caabacadaeafagahaiajakalamanaoapaqarasatauavafawaxayazaAaBaCaDaEaFaGaHaIaJaKaLamapaMaNaOaPaQaRaSaTaUabaVaWaXaYaxaZagava0ada1aXa2a3a4a5a6a7a8a9aFaIa+a-aPaSaabbbcbdbebfbgbhbibjbTakblbmbnbobpbqbrbsbtbubqalavbwbxbybzbAbBbCbDbEbiataFbGbobHbIbJbKbLbMbNbObPbQbtbRbSbqbTbHbKbUbVbPbWbXblbYbZbmbMb0b1bNbXb2bOa3b4bJaxb5b6bCbBb7b8bybAa9b4a+b-bfbgbacbc3acczazbdcecAbDbfcgcwbKahcicNajcWbObkclcLbnbmcnckb2bjcQbocpcJbIbqcrbrcscsbocVbkc1b0blcUbpcqcTbpbtcucsajavcfc6b7becdc8b5bgcwckaraxcRbscrcSbtcGbmcZbYbncUaaayczcac-bAcBcCcDcEcRaQaFcGcHaGaHcIcJcKcLc+bbcMcNcVacaOcuahaPcyaQc2aRcNcycibScabEcFc-a3bicTcoanaUchc4b+aGcHc9aVcWcXcYc9bccQcYaZcea0aOcFbucxcubMaTcUcLavbwcvcEbPcZawaZc1aWaRcMczchbebAcLc5aYcBaEaVc8aIcDcbbcbCcJc7aWcDaCaXc6aKcBcdbScjbp-ZZmZZZdZ8WmDWmdmdmZmZmdmdWaZaZmZmZaZaZm4YmSnJnppZmp-ZppZZZBQMMzMMMoMPLziJzwzwzMzMzwzwLvMvMzMzMvMvM5SNzzzozAAMzAQgBAMMg}}.

Experimentally and on average the search for \phard{} unknot diagrams using Procedure~\ref{meth_unknot} is less efficient than Procedure~\ref{meth_compo}: it checks an average of $163.408$ diagrams, with a standard deviation of $117.754$, before finding a \phard{} one.
On $10$ parallel threads, this process takes on average $12$ minutes with a standard deviation of $35$ minutes.
Essentially, one can encounter outliers taking a very long time (several hours) on the verification step even though many of them are generated and certified in less than a minute of walltime (and 90\% are generated and certified in less than $15$ minutes).
Note that the exhaustive search of RIII Reidemeister moves is the main time-consuming bottleneck of this procedure.
In particular, compared to Procedure~\ref{meth_compo}, this method inherently requires more time on the verification step since the braid doubling step tends to create diagrams with many more crossings, thus increasing the number diagrams obtained using RIII moves.
Altogether, Procedure~\ref{meth_unknot} is a positive answer to Question~\ref{qu_unknot_phard}, although a faster and more consistent procedure would be much more satisfactory.

By definition of \phard{}ness, the only way to simplify our unknot diagrams using \Regina\ or \SnapPy\ is to use \Regina's \twrfont{simplifyExhaustive()} with a sufficiently large value of \twrfont{height}, we have no clue on what this value should be.
The diagrams requiring the highest \twrfont{height} possible in the experiments of \cite{Mesmay_hard_unknot} needed only a \twrfont{height} of $3$.
However, it is a common conjecture that diagrams requiring arbitrarily large \twrfont{height} exist, and the size of the Reidemeister diagram increases so quickly with \twrfont{height} that an exhaustive search very quickly becomes intractable.
In practice, one usually resorts to constructing the knot exterior and analysing it instead, which is often found to be very effective;
for example, see~\cite{Burton_experimental_poly}.

Our diagrams of the unknot strikingly differ from this experience: the triangulations of their exteriors, which are all solid tori, are often \rehard{}.
It often happens that \emph{none} of \Regina's existing tools are able to simplify or recognise these solid tori.
Such tough triangulations of the solid torus for \Regina\ are a novelty.

\paragraph*{Other methods.}
We tried to simplify our diagrams using other methods.
When trying Dynnikov moves at random, they experimentally need at least $\mathcal{O}(c^3)$ moves to be untangled where $c$ is the number of crossings.
To put this in perspective, we tried to generate diagrams of the unknot by applying random Dynnikov moves on a standard grid diagram of the unknot of size $n$ (this is the size of the grid which can contain up to $n^2$ crossings).
Even by applying $\mathcal{O}(n^4)$ random moves to generate such diagrams, they could always be untangled to the trivial diagram in $\mathcal{O}(n)$ Dynnikov moves.
Although our diagrams require a number of Dynnikov moves far from the large $(236c)^{11}$ upper bound of Lackenby \cite{Lackenby_Poly_bound}, they seem to be far tougher than the ones naively generated with the method above.
We provide on our repository \url{https://github.com/AlexHe98/hardknot} a basic implementation for a randomised simplification relying on Dynnikov moves as well as a program generating the naive diagrams of the unknot mentioned here.

As for Knoodle \cite{Knoodle}, it turns out to be lightning fast on our examples, untangling the entirety of our dataset in a matter of seconds.
However, this fact requires using the powerful reembedding feature of Knoodle, which is its main novelty.
Indeed, their implementation allows for turning off this feature and only using diagrammatic modifications, in which case our diagrams all resist simplification.
Finally, the factorisation algorithm of \cite{He_factorisation_arxiv, He_factorisation} can be applied to any knot to compute the number of summands in its prime factorisation. 
The unknot is the only knot which has $0$ such prime knots composing it.
This algorithm appeared to be experimentally also very effective on our dataset.

\section{Tough and hard triangulations}
\label{sec_hard_tri}

In this section we mostly discuss \rehard\ triangulations of the solid torus and of $\Sp^3$.
Our focus on \rehard{}ness is due to the growth, which is at least exponential, of the Pachner graph with the number of tetrahedra, which means that certifying \thard{k}ness even for $k=2$ is typically infeasible even for moderately large triangulations.
Nevertheless, we are able to present the first examples of triangulations of $\Sp^3$ which are \thard{2}, thus disproving Conjecture~1 of~\cite{Burton_Pachner_sphere}.

\begin{figure}[htbp]
\begin{center}
\includegraphics[scale=1]{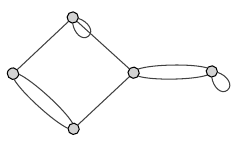}
\caption{The dual graph of \texttt{fHrAkbcdeepouuk}, a $5$-tetrahedron \rehard\ solid torus which is unaffected by \twrfont{simplify()}.}
\label{pic_dual_simple_torus}
\end{center}
\end{figure}

It is worth mentioning that small \rehard\ triangulations (say, with under $20$ tetrahedra) are less interesting from a practical standpoint, since many other techniques become feasible for such triangulations.
As an extreme example, the triangulation of the solid torus with isomorphism signature \texttt{\seqsplit{fHrAkbcdeepouuk}} (whose dual graph is pictured in Figure~\ref{pic_dual_simple_torus})
is \rehard\ because it does not admit any $4$--$4$ moves or book opening moves, and hence there is nothing that \Regina's \twrfont{simplify()} routine can do to move away from the local minimum.
Nevertheless, due to the small number of tetrahedra, this triangulation is easily simplified by \Regina's \twrfont{simplifyExhaustive()} with \twrfont{height=2}, and \Regina's normal surface techniques quickly recognise that it is homeomorphic to the solid torus.

Using our \rehard\ $3$-sphere triangulations, there are straightforward ways to generate triangulations of many other manifolds which are strong candidates to be hard instances, although we do not test these thoroughly.
For example, by taking a connected sum with one of our \rehard\ $3$-spheres, we can obtain candidates for \rehard\ triangulations of any $3$-manifold.
Also, by performing suspensions of our \rehard\ triangulations of $\Sp^3$, we can obtain triangulations of $\Sp^4$ which are likely to be hard to simplify.

\subsection{\rehard\ triangulations of the solid torus}

As mentioned at the end of \cref{sec_hard_knots}, the exteriors of our hard unknot diagrams are, with high probability, strikingly difficult for \Regina\ to simplify or recognise.
It follows that it is very easy to produce \rehard{} triangulation of the solid torus in the following way:
generate a hard diagram of the unknot using Procedure~\ref{meth_unknot}, look for a local minimum in the number of crossings using \Regina{}'s \twrfont{simplify()}, and then test whether this local minimum is \rehard{}.
To reduce the influence of the randomness of \Regina's \twrfont{simplify()} function, but without making our \rehard{}ness test impractical to run, we consider a triangulation to be \rehard{} if \Regina{}'s \twrfont{simplify()} fails $25$ times on it.

\begin{method}\label{meth_torus} To obtain a \rehard{} triangulation of the solid torus, given a (positive) \twrfont{cap} on the number of attempts for any single diagram:
\begin{enumerate}[(1)]
\item \label{stp_torus_start} Generate a hard diagram $D$ of the unknot using Procedure~\ref{meth_unknot}, and set \twrfont{attempts} to be $0$.
\item \label{stp_exterior} Increment \twrfont{attempts} by $1$, and use the diagram $D$ to construct a triangulation $\T$ of the knot exterior (which is, of course, homeomorphic to the solid torus).
\item\label{stp_torus_simplify} Simplify $\T$ using \Regina{}'s \twrfont{simplify()}.
\item \label{stp_torus_loop} Apply \Regina{}'s \twrfont{simplify()} $25$ times on $\T$:
\begin{itemize}
\item If $\T$ has $2$ tetrahedra or less: restart from Step~\ref{stp_exterior} if \twrfont{attempts} is still strictly less than the \twrfont{cap}, or restart from Step~\ref{stp_torus_start} if \twrfont{attempts} is already equal to \twrfont{cap}.
\item If $\T$ was simplified: repeat Step~\ref{stp_torus_loop}.
\item Otherwise, $\T$ is \rehard{}.
\textbf{Terminate with output $\T$}.
\end{itemize}
\end{enumerate}
\end{method}

Of course, Procedure~\ref{meth_torus} can be readily adapted to produce triangulations that are even more robustly \rehard, by increasing the number of times \twrfont{simplify()} is repeated in Step~\ref{stp_torus_loop}.
In our data, we used \Regina's \twrfont{Link.complement()} and \twrfont{Triangulation3.truncateIdeal()} routines to construct the exterior in Step~\ref{stp_exterior}; their output is not deterministic.

Experimentally, Procedure~\ref{meth_torus} is very reliable in the sense that with \twrfont{cap} equal to $1$, we obtain a \rehard{} triangulation from the first diagram generated with $93\%$ chance;
this already increases to over $99\%$ if we take \twrfont{cap} to be $2$.
Its running time is essentially the running time of Step~\ref{stp_torus_start}, with the rest of the procedure usually taking no more than $1$ second.

We could not find a diagram obtained by Procedure~\ref{meth_torus} which could not yield a \rehard{} triangulation.
Only an extremely small portion -- less than $0.2\%$ -- of our hard unknot diagrams required more than $5$ repetitions of \cref{meth_torus} to produce a \rehard{} triangulation.

\begin{figure}[htbp]
\begin{center}
\includegraphics[scale=1]{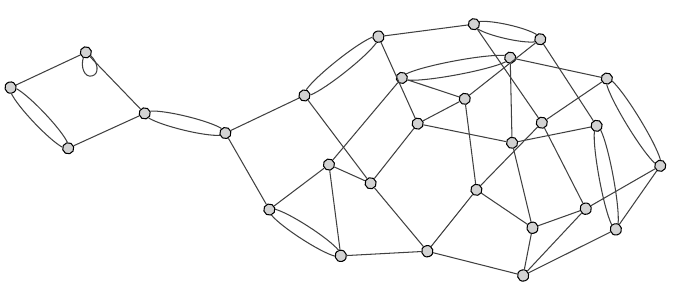}
\caption{The dual graph of a $28$-tetrahedron \rehard\ solid torus.}
\label{pic_dual_solid_torus}
\end{center}
\end{figure}

Figure~\ref{pic_dual_solid_torus} shows the dual graph of a triangulation of the solid torus, with isomorphism signature \texttt{\seqsplit{CHrAwzLPvAvMLMzAPQPQbcdehjiknlsruvrwutwAxzxBAABBpouumpwwaheeunoivsemelfejrqm}}.
One can notice the boundary component represented by two vertices of degree $3$ on the left of the picture.

\subsection{\rehard\ triangulations of \texorpdfstring{$\Sp^3$}{}}

Once a \rehard{} triangulation $\T$ of the solid torus is obtained, we can obtain a potentially \rehard\ triangulation of $\Sp^3$ by appropriately gluing $\T$ to any knot exterior that we like.
As with all our constructions, it is possible that the triangulations obtained this way could be simplified using \Regina{}'s \twrfont{simplify()}.
Hence, we try to obtain a local minimum of the number of tetrahedra by repetitively applying \Regina{}'s routine \twrfont{simplify()}, until either the triangulation is simplified to a trivial one or the routine ceases to modify it.

\begin{method}\label{meth_filling} To obtain a \rehard{} triangulation of $\Sp^3$, given a positive \twrfont{cap} on the number of attempts for any single knot exterior $C$:
\begin{enumerate}[(1)]
\item \label{stp_filling_start} Generate a \rehard\ triangulation $\T$ of the solid torus using Procedure~\ref{meth_torus}, and set \twrfont{attempts} to $0$.
\item \label{stp_meridian} Modify $\T$ so that a meridian $m_\T$ and longitude $\ell_\T$ are realised as boundary edges of $\T$.
\item \label{stp_filling_exterior} Compute a triangulation of a knot exterior $C$ with a meridian $m_C$ and longitude $\ell_C$ given by boundary edges.
\item \label{stp_filling_gluing} Increment \twrfont{attempts} by $1$, and glue $\T$ and $C$ by identifying $m_\T$ with $\ell_C$ and $\ell_\T$ with $m_C$ to obtain a triangulation $S$ of $\Sp^3$.
\item \label{stp_filling_loop} Apply \Regina{}'s \twrfont{simplify()} $25$ times on $S$:
\begin{itemize}
\item \label{stp_filling_test} If $S$ has $2$ tetrahedra or less:
repeat from Step~\ref{stp_filling_gluing} if \twrfont{attempts} is less than the \twrfont{cap}, or restart from Step~\ref{stp_filling_start} otherwise.
\item If $S$ was simplified: repeat Step~\ref{stp_filling_loop}.
\item Otherwise, $S$ is \rehard{}, return it.
\end{itemize}
\end{enumerate}
\end{method}

The Step~\ref{stp_meridian} above can be trickier than one might think for \Regina{}.
Indeed, as mentioned in \Regina{}'s documentation, the \twrfont{meridian()} routine for computing the meridian of a knot exterior relies on heuristics for recognising triangulations of $\Sp^3$ which are usually highly effective in practice, but are not guaranteed to terminate.
However, our \rehard\ triangulations of the solid torus are especially likely to cause problems for these heuristics, and hence we found that the \twrfont{meridian()} routine regularly got stuck.
We resorted to either aborting any meridian search taking too long, or incorporating a more powerful algebraic package than the one included in \Regina\, namely \GAP\ \cite{GAP}.

In the latter case, we use \GAP\ to verify that our triangulations are indeed $3$-spheres by attempting to trivialise the fundamental group obtained from the triangulation.
Often this requires using \twrfont{simplifyUpDown()} to obtain a different triangulation, and hence a different presentation.
The combination of \GAP\ with \twrfont{simplifyUpDown()} appeared to be powerful enough to find a meridian in each of our examples in less than $2$ seconds.

A couple of interesting observations arise from this.
First, this application of \twrfont{simplifyUpDown()} mimics the role of \SnapPy's \twrfont{randomize()} routine, and constitutes another useful tool for triangulation analysis.
Second, the need for \twrfont{simplifyUpDown()} implies that we managed to obtain some presentations of the trivial group which appear to be very difficult to recognise without knowing that they come from a triangulation of the $3$-sphere.

Since \twrfont{simplify()} has a random behaviour, setting \twrfont{cap} to be greater than $1$ offers a reasonable new chance to succeed in finding a local non-global minimum of the number of tetrahedra.
In our experiments we usually took \twrfont{cap} to be $5$, which appeared to be efficient.
We now discuss several different knot exterior triangulations that we use to fill the complement of $\T$ in Step~\ref{stp_filling_exterior}.

\begin{figure}[htbp]
\begin{center}
\includegraphics[scale=1]{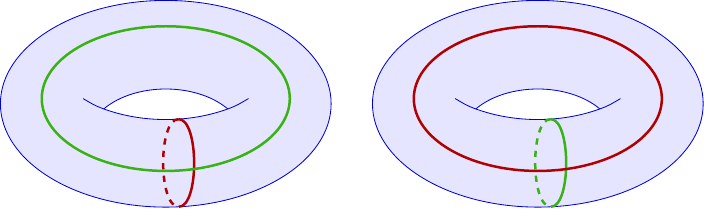}
\caption{Construction of $\Sp^3$ by identifying the boundaries of the two illustrated solid tori via a homeomorphism swapping the illustrated meridian and longitude curves: the boundaries are glued together in such a way that the pairs of curves with matching colours are identified.}
\label{pic_fill_mirror}
\end{center}
\end{figure}

\paragraph*{Filling the complement with a copy.}
A first straightforward idea to obtain a \rehard\ triangulation of $\Sp^3$ from a \rehard\ triangulation $\T$ of the solid torus is to fill the complement with a copy of itself and swap meridian and longitudes during the gluing (see Figure~\ref{pic_fill_mirror}). 

\begin{figure}[htbp]
\begin{center}
\includegraphics[scale=0.325, angle = 270]{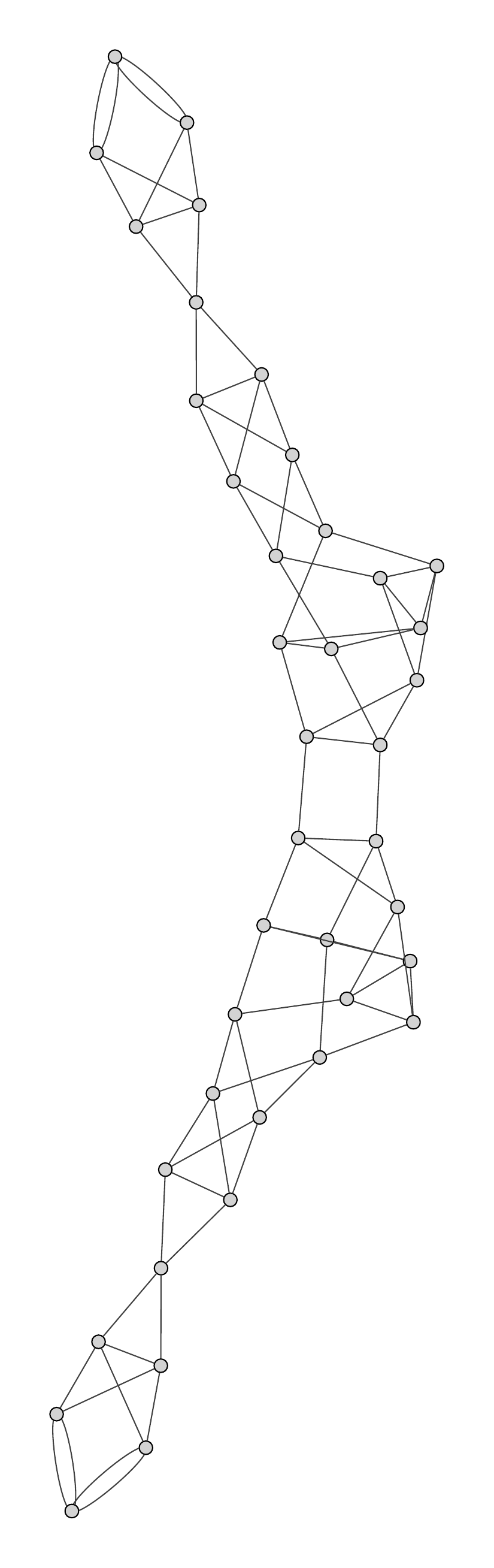}
\caption{The dual graph of a triangulation of $\Sp^3$ obtained by gluing two copies of $\T$.}
\label{pic_mirror}
\end{center}
\end{figure}

This method is experimentally highly effective:
a \rehard\ triangulation is obtained in Step~\ref{stp_filling_loop} with only one attempt in more than $99.3$\% of cases.
Provided one has an efficient algorithm for Step~\ref{stp_meridian}, the time-consuming part of Procedure~\ref{meth_filling} is the search for a hard triangulation of the solid torus by first generating a \phard\ diagram of the unknot.
This fact will be true for all the different filling methods discussed here.
If a triangulation of the solid torus is provided right away, Procedure~\ref{meth_filling} with this gluing takes an average of $1.365$ seconds, with standard deviation $1.699$ seconds.
The biggest downside of this method is that it usually creates large triangulations: the average size for triangulations obtained this way in our experimentations is $253.850$.
The dual graph of an example of a \rehard\ triangulation of $\Sp^3$ with $40$ tetrahedra obtained this way is displayed in Figure~\ref{pic_mirror};
its isomorphism signature is: \texttt{\seqsplit{OLLAAvQLwLLPPPMLvwMQwAPMvMMkbedeefhjilkoqpqsqsttvwyBADBBCEFHGHIKMLNNNhhnteanaxulsxbpphfwgvespgvjwbumepsasahxip}}.

\begin{figure}[htbp]
\begin{center}
\includegraphics[scale=1]{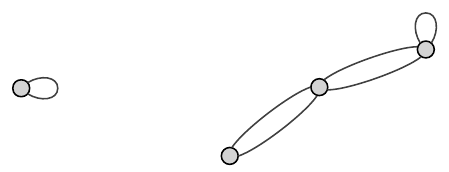}
\caption{Dual graphs of layered solid tori with $1$ tetrahedron (left) and $3$ tetrahedra (right).}
\label{pic_layered_torus}
\end{center}
\end{figure}

\paragraph*{Filling the complement with a layered solid torus.} A way to drastically reduce the size of the triangulations obtained with Procedure~\ref{meth_filling} is to take a layered solid torus instead of a copy of $\T$.
A \emphdef{layered solid torus} is obtained from a $1$-tetrahedron triangulation of the solid torus (see Figure~\ref{pic_1t_solid_torus}) by performing layering moves.
In our case, we perform two of them so that both the meridian and longitude of the layered solid torus $L$ appear as boundary edges, thereby facilitating the appropriate gluing to $\T$ (see Figure~\ref{pic_layered_torus}). 

Filling with a layered solid torus tends to offer significant simplifications during Step~\ref{stp_filling_loop}, especially compared to filling with a copy.
These simplifications appear to often reduce the triangulation to a trivial one since the average total number of attempts for Procedure~\ref{meth_filling} with \twrfont{cap=5} and with this filling is $7.09$.
The time to find a \rehard\ triangulation this way was $11.129$ seconds on average, with standard deviation $24.285$ seconds, when the \rehard\ triangulations of the solid torus are precomputed.
As expected, the triangulations obtained with this filling are typically much smaller than the previous one, with an average size of $119.26$.
The dual graph of a \rehard\ triangulation of $\Sp^3$ with $44$ tetrahedra obtained in this way is shown in Figure~\ref{pic_mirror};
its isomorphism signature is \texttt{\seqsplit{SLLLAvwPLPPvzzPvAzwQwPvwQAAQQQcbdedfhkmplqnnurxzyzDBGByFCHLOILJOKMKQQPQRRPPRafargaoilvaavpvurnraitmstvopuguxmiiksocsogwjk}}.

\begin{figure}[htbp]
\begin{center}
\includegraphics[scale=0.4, angle = 270]{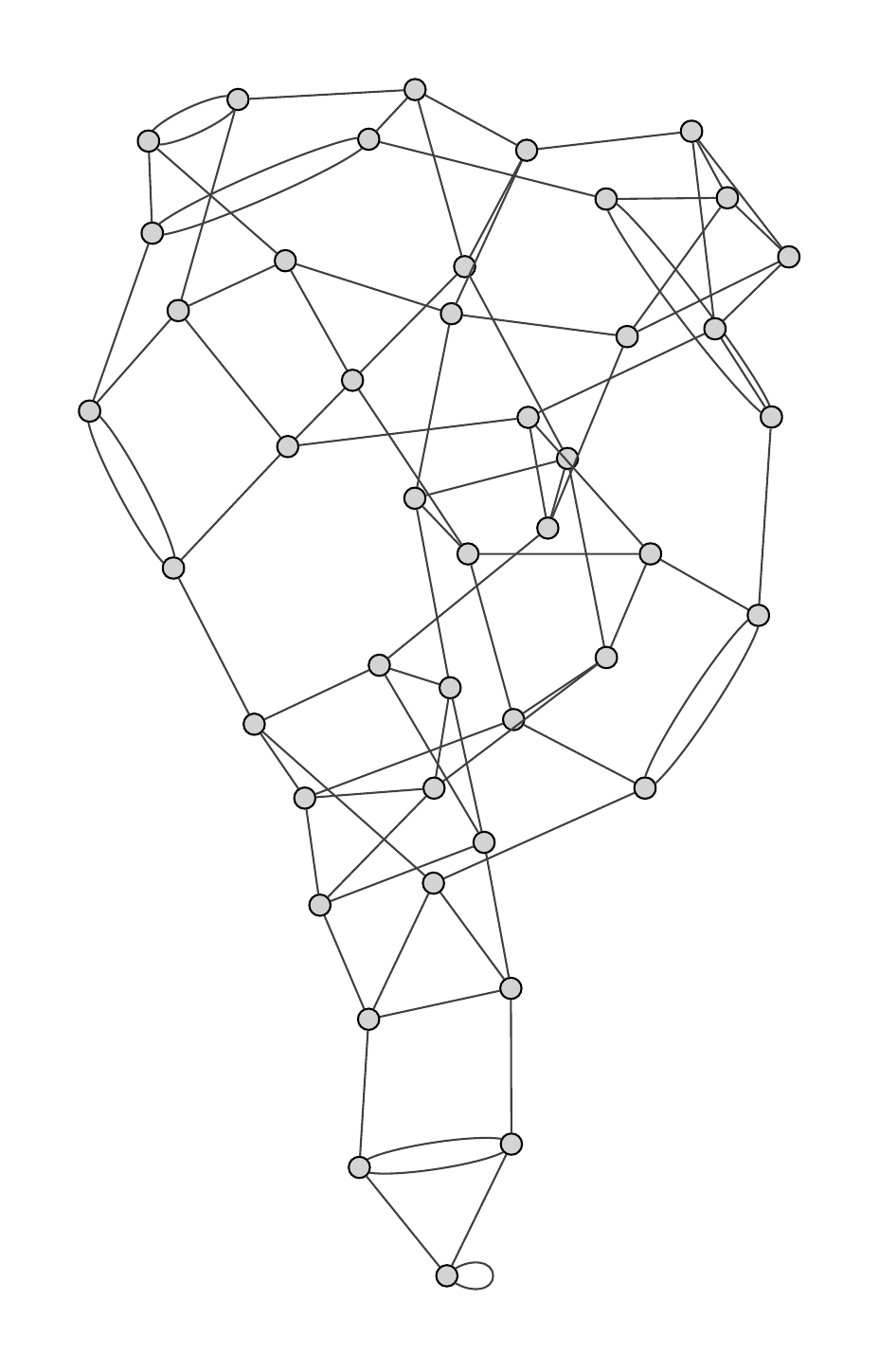}
\caption{The dual graph of a triangulation of $\Sp^3$ obtained by gluing a layered solid torus to $\T$.}
\label{pic_layered_filling}
\end{center}
\end{figure}

\begin{figure}[htbp]
\begin{center}
\includegraphics[scale=1]{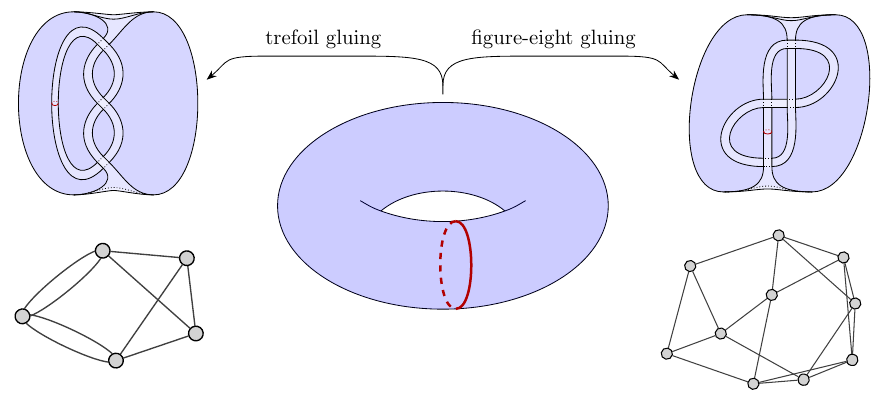}
\caption{Gluing $\T$ to the exterior of a trefoil knot (upper left) or a figure-eight knot (upper right) to obtain $\Sp^3$.
The dual graphs of the resulting triangulations are shown on the lower left and lower right, respectively.}
\label{pic_gluing_knot_comp}
\end{center}
\end{figure}

\paragraph*{Filling with a non-trivial knot exterior.}
In our experiments, in order to keep the triangulation size small, while simultaneously hoping to reduce the number of attempts required in Procedure~\ref{meth_filling},
we mostly tried to fill with the exterior of the trefoil knot or of the figure-eight knot, although in principle the exterior of any non-trivial knot could be chosen. 
A dual graph of a small-size triangulation for each of the trefoil knot exterior and the figure-eight knot exterior can be seen at the bottom of Figure~\ref{pic_gluing_knot_comp};
they can be obtained with the isomorphism signatures \texttt{fLHPccdeeeqcieh} and \texttt{kfLPfzQQdefghjiijjramkrqudaj} respectively.

The outcomes that we obtained for both knot exteriors are very similar so we combine the analysis here.
Gluing such non-trivial knot exteriors to $\T$ experimentally appeared to be as effective as filling with a copy of $\T$:
in more than $99.2$\% of cases, only one attempt is required in \cref{meth_filling}. 
Moreover, the average size is significantly lower: around $137$ tetrahedra on average.
The generation time, if a \rehard\ triangulation of the solid torus is precomputed, is below $3$ seconds on average.

\begin{figure}[htbp]
\begin{center}
\includegraphics[scale=1]{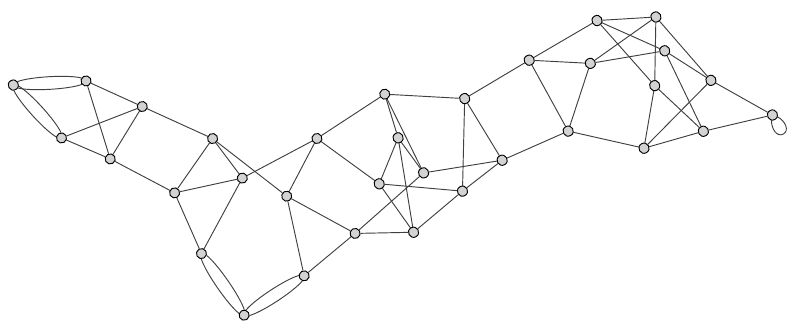}
\caption{The dual graph of a triangulation of $\Sp^3$ obtained by gluing $\T$ to an exterior of the trefoil knot.}
\label{pic_trefoil_exterior}
\end{center}
\end{figure}

\begin{figure}[htbp]
\begin{center}
\includegraphics[scale=1]{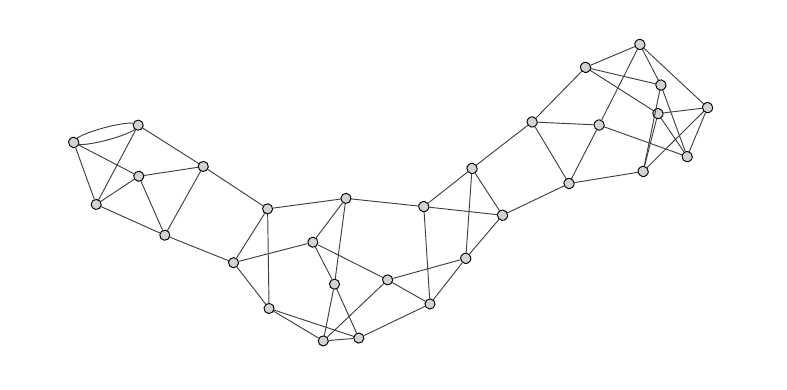}
\caption{The dual graph of a triangulation of $\Sp^3$ obtained by gluing $\T$ to an exterior of the figure-eight knot.}
\label{pic_eight_exterior}
\end{center}
\end{figure}

The dual graphs of two triangulations obtained with this method can be observed in \cref{pic_trefoil_exterior,pic_eight_exterior}. 
The isomorphism signature for the $33$-tetrahedron triangulation pictured in Figure~\ref{pic_trefoil_exterior} is \texttt{\seqsplit{HLLAwwAzzvQLPQPzwwPzPQPbedeeghjknmnnrtquttvuvxyBCDFEDEFGGhhntefhflhnrwopvaqacnccqpalnkbvgxk}}.
The triangulation pictured in Figure~\ref{pic_eight_exterior} has $30$ tetrahedra and has isomorphism signature \texttt{\seqsplit{ELLLQvAvzAQLMPzPvvQQQbdeeggjjmnlnnqpqtsttvwBDACDBDCCxnidpvendcfofilctndlsattinjwvwn}}.
In both these pictures, the dual graph of the knot exterior appears to have survived the simplification steps of Procedure~\ref{meth_filling}.

\subsection{Triangulations resistant to up-down simplification}
\label{sec_updown}

We decided to investigate further the toughness of our \rehard\ spheres by attempting to simplify them using the new heuristic \twrfont{simplifyUpDown()} developed for the next release of \Regina.
An anonymised snapshot of the pull request containing the proposed update to \Regina\ is available at \url{https://github.com/regina-normal/regina/pull/100}, and we have also made a version of \twrfont{simplifyUpDown()} available in our repository \url{https://github.com/AlexHe98/hardknot}.

We ended up putting the threshold for \vrehard{}ness at $25$ consecutive attempts of \twrfont{simplify()} followed by $5$ consecutive attempts of \twrfont{simplifyUpDown()} (with the standard parameter \twrfont{max23$=128$}) without reducing the number of tetrahedra.
The threshold on \twrfont{simplifyUpDown()} may seem low compared to the one on \twrfont{simplify()}, but recall that every call of \twrfont{simplifyUpDown(max23)} performs up to $\left\lceil 6\log_2 (\text{\twrfont{max23}}) \right\rceil$ rounds of up-down simplification.
We tried to produce \vrehard{} triangulations by replacing Step~\ref{stp_filling_loop} of Procedure~\ref{meth_filling} with:
``Apply \Regina{}'s \twrfont{simplify()} $25$ times, followed by \twrfont{simplifyUpDown()} $5$ times, on $S$''.

We observe that this new routine successfully simplifies many -- but not all -- of our tough triangulations for which \Regina{}'s previous techniques failed.
For the standard value, $128$, of \twrfont{max23}, only around $10$\% of our \rehard\ triangulations produced \vrehard{} ones (some of them remained unchanged).
Moreover, we find that our tough triangulations vary dramatically in their resistance to up-down simplification, with some being simplified with \twrfont{max23} equal to $1$, while others remain resistant even with \twrfont{max23} equal to $512$.

The filling methods discussed previously were very unequal in their effectiveness at producing \vrehard{} triangulations.
A bit less than $45$\% of the \vrehard{} triangulations that we got came from filling with a copy. 
Around $55$\% came from filling with a knot exterior, and a residual $1$\% came from filling with a layered solid torus.
It may be that this disparity at least partly comes from the fact that the various filling methods produce triangulations whose sizes are quite different on average.

\subsection{Hard triangulations of \texorpdfstring{$\Sp^3$}{S3}}
\label{subs_hard_tri}

We discuss here \thard{k}ness of our triangulations of $\Sp^3$. 
Many of our examples turned out to be incredibly resistant to all of \Regina{}'s routines, as well as various ad hoc tricks that one can manually perform in order to simplify a triangulation.
Hence, it made sense to challenge a $15$-year-old conjecture of Burton~\cite[Conjecture 1]{Burton_Pachner_sphere}, which states, in our terminology, that there are no \thard{k} triangulations of $\Sp^3$ with $k \geq 2$.

In theory, our task is simple: we must provide a triangulation $S$ of $\Sp^3$, and verify that $S$ lies in a component of $\pachner_1^{(|S|+2)}(\Sp^3)$ which does not contain any triangulations of size strictly less than $|S|$.
In practice, however, such a component of the truncated Pachner graph can be prohibitively large.
Hence, disproving the conjecture requires striking a delicate balance.
On one hand, we want to limit the size of the triangulation, and thereby keep the size of the truncated Pachner component in check.
On the other hand, Burton's experimental results~\cite{Burton_Pachner_sphere} suggest that we might require a sizeable number of tetrahedra to find a \thard{2} triangulation.
Hence, the most promising candidates for counterexamples were our \vrehard{} triangulations with as few tetrahedra as possible.

Computing the truncated Pachner graph using \Regina's \twrfont{simplifyExhaustive($2$)} is highly memory demanding since the entire computed graph is stored.
Thanks to this, every new triangulation obtained by applying an elementary move is either identified as an existing vertex or added to the graph.
In addition, this allows recovering a reduction sequence to a triangulation with fewer vertices if such a triangulation is found.
As a consequence, on our first serious attempts, which required a supercomputer allowing up to $48$ hours of walltime and $3$TB of RAM, we regularly ran short of time or RAM. 
To alleviate the memory issue that we faced, we developed an alternative to \twrfont{simplifyExhaustive()} to certify \thard{2}ness by deleting every vertex in the Pachner graph whose entire neighbourhood has already been explored.
Another slight modification compared to \twrfont{simplifyExhaustive()} was to perform a true breadth-first search of the truncated Pachner graph, whereas \twrfont{simplifyExhaustive()} prioritises computing the neighbourhoods of triangulations with fewer vertices.

\begin{figure}[htbp]
\begin{center}
\includegraphics[scale=1]{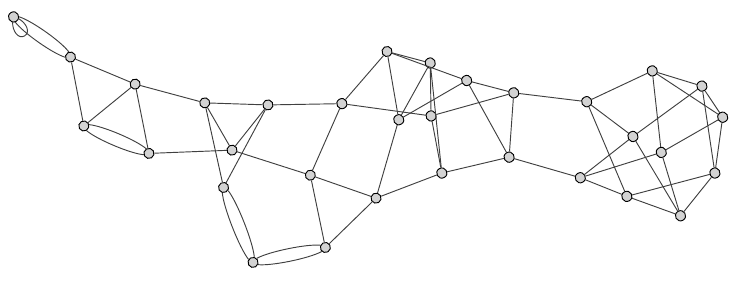}
\caption{The dual graph of $S_{32}$ the first ever \thard{2} triangulation of $\Sp^3$.
It has $32$ tetrahedra.}
\label{pic_32_2hard}
\end{center}
\end{figure}

Using our alternative algorithm, we were able to prove that $2$ of our \vrehard\ examples are \thard{2}, thus providing the first ever examples of \thard{2} triangulations of $\Sp^3$.
The first one is a $32$-tetrahedron triangulation which we will call $S_{32}$, and has isomorphism signature \texttt{\seqsplit{GLLAwPLwPwzzPMAAvMvAQQccdecegikilnnnqrttutvuvyzDBCFDEFEFhsmrqmfhnkpijlquffsasaoshahnvgocb}};
its dual graph is displayed in Figure~\ref{pic_32_2hard}. 
It was obtained with Procedure~\ref{meth_filling} by attaching the exterior of the figure-eight knot to a $23$-tetrahedron \rehard\ triangulation of the solid torus. 
The simplification algorithm then could only remove a single tetrahedron.
The connected component of the truncated Pachner graph containing this triangulation contained a total of $2940$ triangulations with $32$ tetrahedra, all of which are \thard{2} by definition.

\begin{figure}[htbp]
\begin{center}
\includegraphics[scale=1]{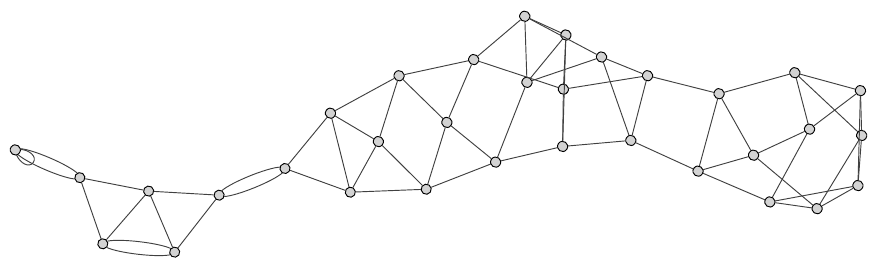}
\caption{The dual graph of $S_{33}$, a $33$-tetrahedron \thard{2} triangulation of $\Sp^3$.}
\label{pic_33_2hard}
\end{center}
\end{figure}

The second one, which we will call $S_{33}$, has $33$ tetrahedra and isomorphism signature \texttt{\seqsplit{HLLAAwLwPPwvwQAAMLvPwQQcdecefgikklmonsrttvtwvwyADEDEGFFGGhsmrqjhnannxnnnfhqeebjbbidaijcckbr}}.
Its dual graph is shown in Figure~\ref{pic_33_2hard}.
It was also obtained with Procedure~\ref{meth_filling} by attaching the exterior of the figure-eight knot to a $104$-tetrahedron \rehard\ triangulation of the solid torus. 
The triangulation of $\Sp^3$ obtained this way had $114$ tetrahedra and was \rehard\ but not \vrehard\, since \twrfont{simplifyUpDown()} found this local minimum at $33$ tetrahedra.
The connected component of the truncated Pachner graph containing this triangulation contained in total $5760$ triangulations with $33$ tetrahedra, and again these are all \thard{2}.

Taking all these examples together, we therefore found a total of $8700$ \thard{2} triangulations of $\Sp^3$.
Appendix~\ref{app_hard_examples} gives a detailed presentation of the constructions of the two initial triangulations, as well as data on their components of the respective truncated Pachner graphs.
We also briefly discuss there an example with $39$ tetrahedra, for which the allowed runtime was exceeded and which gives us a hint on the maximum number of tetrahedra on which a certification attempt can be envisioned.

\subsection{Sockets and plugging}\label{ssec_socket}
The pictures of dual graphs of tough and hard triangulations presented in this paper all present bottlenecks: a small set of edges (typically $2$ or $4$) whose deletion disconnects the dual graph.
These pictures were not cherry-picked from our database to display this kind of bottleneck;
it is present in the vast majority of examples that we examined.
A curious common point of all \vrehard{} triangulations that we analysed in detail is that the edges of these bottlenecks correspond in fact to embedded tori
(although for \rehard\ triangulations that we we could simplify with \twrfont{simplifyUpDown()}, such bottlenecks were not necessarily tori).

\begin{figure}[htbp]
\begin{center}
\includegraphics[scale=0.9]{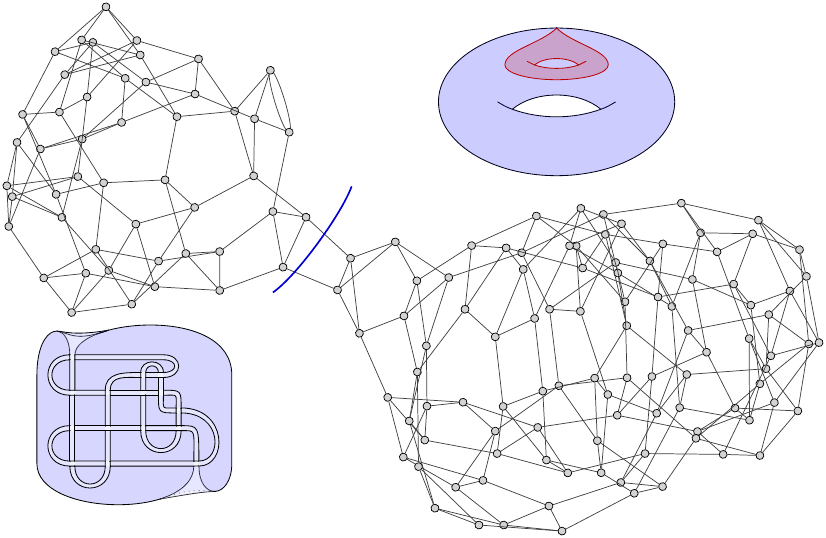}
\caption{Decomposition of $\T_{146}$ into a knot exterior and a socket.}
\label{pic_146_socket}
\end{center}
\end{figure}

Let us detail, as an example, the $146$-tetrahedron triangulation $\T_{146}$ whose dual graph is shown and decomposed in Figure~\ref{pic_146_socket}; its isomorphism signature is \texttt{\seqsplit{-cscLLvLLLvMLvzzzQALzvLAwvwAQzLAMQQLMvPLQQAvLPzzPvvvzvPwMIPwvLwwvMwQwwMzyLQLzQMwwLMPQMAzQAPAQALPQQQMQkbadaiahamaiakasapaqaravaBaAazavaFawaMaIaJaDaCaKaOaJaHaLaGaVaMaLaZaYaZaTaUa1aTaWaSa2aSaUaXa9a+a+a9a1aZa+a9a1acbab-a-a-aabfbfbjbkbibkbzbobmbDbBbqbvbKbvbMbFbQbxbJbybUbWbBbZbHbZbJbRb2b3bKbNbRbLbObTb2bQb+bUb4b7b1bVbWb2b3bYb1b5b4bgc7bhc9b6bhcjcaclcfcdcbcfcmcicccocecnchcmcqcpckcpckcocncrcqcncrcpcrcdwrjaflrjjshuqadmddqacrhuuddfbkvqopjshkfoxsvvpehhaqrbcallxdlxjwfwbahlrggodsaxhjqfaefxhanvxabgvsbstgxsxhrfsetobmllabcfbvvanvfchnsdnmrxqhtqhlibwwwrc}}.

As illustrated in Figure~\ref{pic_146_socket}, cutting along the blue curve -- i.e., disconnecting the triangulation at the bottleneck -- yields two triangulations.
The first one (left in Figure~\ref{pic_146_socket}) is a knot exterior, while the second one is what we call a \emphdef{socket}: a triangulation of $\Sp^3$ from which the interiors of two unlinked solid tori are removed.
Since our triangulations have only $1$ vertex, the boundaries of the two solid tori share this vertex (which is invalid because its link is an annulus), which topologically amounts to taking a trivial arc connecting these two boundary components, and contracting said arc to a point.
We discovered this surprising decomposition by computing the homologies, all null, of the three curves lying on the torus given by the bottleneck, and separately analysing with \SnapPy{} the knot exterior after it was made ideal by contracting its boundary to a point.
The homology computations were possible because the triangulation is that of a solid torus.
They were performed using \Regina's \twrfont{$\T_{146}$.markedHomology(1)} which computes the first homology group $H_1$ of the given manifold, and \twrfont{$H_1$.snfRep()} which computes the homology of an input edge within $H_1$.
\SnapPy{} identified the manifold as being the complement of $K15a61097$, one of the very knots used to generate the \phard{} diagram of the unknot whose exterior gave us $\T_{146}$.
This is remarkable given that the diagram underwent such dramatic transformations:
it was first combined with another prime knot to obtain an intricate unknot, whose exterior then underwent extensive simplification.

Experimentally, this triangulation of the solid torus appeared to be incredibly resistant to simplification.
We filled the complement using all manners presented in Section~\ref{sec_hard_tri}, and all turned out to produce \vrehard{} triangulations of $\Sp^3$, except for the filling with a layered torus which yields a triangulation that could be easily trivialised.
The hard triangulations of $\Sp^3$ obtained in this way contained two bottlenecks corresponding to two tori.
By cutting through each of them individually, one obtains a knot exterior and a solid torus whose meridian and longitude can be computed.
These longitudes can be recovered and tracked on each boundary of the socket. 
Doing so provides a new way to obtain triangulations of $\Sp^3$: glue knot exteriors on the boundaries of the socket identifying the meridian of the knot exterior with the longitudes tracked on the socket. 
We call this operation \emphdef{plugging} in a knot exterior into the socket.

\begin{figure}[htbp]
\begin{center}
\includegraphics[scale=1]{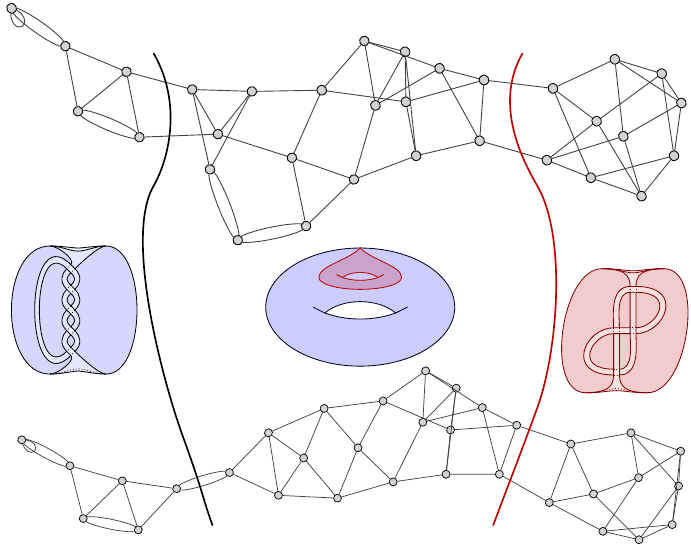}
\caption{$S_{32}$ (top) and $S_{33}$ (bottom) from Section~\ref{subs_hard_tri} decomposed in sockets and knot exteriors.}
\label{pic_hard_socket}
\end{center}
\end{figure}

\begin{figure}[htbp]
\begin{center}
\includegraphics[scale=1]{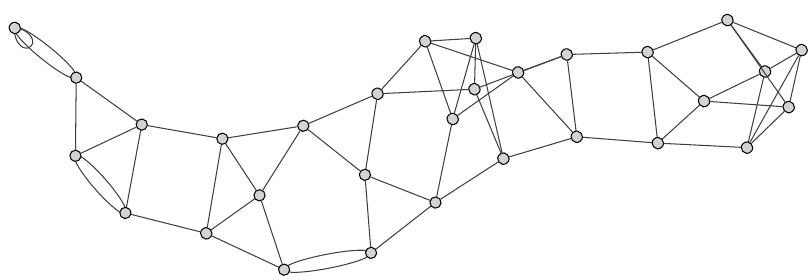}
\caption{A $30$-tetrahedron \thard{2} triangulations of $\Sp^3$.}
\label{pic_30_2hard}
\end{center}
\end{figure}

The \thard{2} examples, $S_{32}$ and $S_{33}$, presented in Section~\ref{subs_hard_tri} display similar decompositions, shown in Figure~\ref{pic_hard_socket}: both triangulations are made of a socket, an exterior of the torus knot $T_{5,2}$ and a figure-eight knot exterior. 
While the figure-eight knot exterior was expected, the torus knot $T_{5,2}$ was not used in our constructions.
Plugging an exterior of the trefoil knot instead of the figure-eight knot into the socket of $S_{32}$ yields a $30$-tetrahedron triangulation that we call $S_{30}$ which is also \thard{2}.
Its isomorphism signature is \texttt{\seqsplit{ELLAwPvAAwwzPMQzLwLQQcdecegiijmmlnqrssusuvvxzDCBDCDChsmrqmfnmxinwaihggcvteardqrconr}}.
Its dual is displayed in Figure~\ref{pic_30_2hard}.
The connected component of $\pachner_1^{32}(\Sp^3)$ containing $S_{30}$ has, in total, $20$ triangulations of  size $30$, which are of course all \thard{2}.

The toughness and hardness of the triangulations obtained by plugging seem to depend both on the socket and the knot exterior plugged in.
For example, plugging trefoil knot exteriors in place of the figure-eight knot exterior into the socket of $S_{33}$ yields a $31$-tetrahedron triangulation which is \emph{not} \thard{2}.
On the other hand, plugging in the exterior of $T_{5,2}$ in place of the figure-eight knot exterior into the respective sockets of $S_{32}$ and $S_{33}$ yields two $36$-tetrahedron triangulations of $\Sp^3$ which are \thard{2}.
Altogether, the plugging/socket method is another way to quickly produce a large number of triangulations of $\Sp^3$ which are likely to be hard.
At present, this method has only been partially automated on our repository \url{https://github.com/AlexHe98/hardknot}.
The detection of sockets must be done by hand, and plugging in is implemented when one side of the socket is filled.

\paragraph*{Acknowledgements} We thank Nathan Dunfield, Marc Lackenby, Eric Sedgwick, Jonathan Spreer, and Mehdi Yazdi for interesting conversations which influenced and strengthened this project.
We also thank the Leibniz-Zentrum f\"ur Informatik at Schloss Dagstuhl, as well as the organisers and other participants of the seminar Intractability in Geometry and Topology (26122), for providing a stimulating atmosphere which spurred the initiation of this project.
Corentin Lunel was supported by the GA\v{C}R grant 25-16847S.
This research was undertaken with the assistance of resources from the National Computational Infrastructure (NCI Australia), an NCRIS enabled capability supported by the Australian Government.

\paragraph*{Tool Use.}
We made, of course, extensive use of the software packages \Regina{} \cite{Regina} and \SnapPy{} \cite{SnapPy}.
As mentioned earlier we also used \GAP{} \cite{GAP}.
No AI was involved in this work.


\bibliographystyle{plainurl}
\bibliography{biblio}

\begin{thebibliography}{10}

\bibitem{Alexander_th_braid}
J.~W. Alexander.
\newblock A lemma on systems of knotted curves.
\newblock {\em Proc. Natl. Acad. Sci. U.S.A.}, 9(3):93--95, 1923.
\newblock \href {https://doi.org/10.1073/pnas.9.3.93}
  {\path{doi:10.1073/pnas.9.3.93}}.

\bibitem{AlexanderBriggs_KnottedCurves}
J.~W. Alexander and G.~B. Briggs.
\newblock On types of knotted curves.
\newblock {\em Ann. Math.}, 28(1/4):562--586, 1926.
\newblock \href {https://doi.org/10.2307/1968399} {\path{doi:10.2307/1968399}}.

\bibitem{Applebaum_unknotting}
Taylor Applebaum, Sam Blackwell, Alex Davies, Thomas Edlich, Andr{\'a}s
  Juh{\'a}sz, Marc Lackenby, Nenad Toma{\v{s}}ev, and Daniel Zheng.
\newblock The unknotting number, hard unknot diagrams, and reinforcement
  learning.
\newblock {\em Exp. Math.}, pages 1--19, 2025.
\newblock \href {https://doi.org/10.1080/10586458.2025.2542174}
  {\path{doi:10.1080/10586458.2025.2542174}}.

\bibitem{K3_list}
R.~I. Baykur, R.~Kirby, and D.~Ruberman, editors.
\newblock {\em K3: A New Problem List in Low-Dimensional Topology}, volume 295
  of {\em Mathematical Surveys and Monographs}.
\newblock American Mathematical Society, 2026.
\newblock \href {https://doi.org/10.1090/surv/295}
  {\path{doi:10.1090/surv/295}}.

\bibitem{Breen_legendrian_unknot}
Joseph Breen, Austin Christian, and Angela Wu.
\newblock Hard {Legendrian} unknots, 2026.
\newblock \href {https://arxiv.org/abs/2604.27213} {\path{arXiv:2604.27213}}.

\bibitem{Burde_knot_book}
Gerhard Burde, Heiner Zieschang, and Michael Heusener.
\newblock {\em Knots}.
\newblock De Gruyter, third edition, 2013.
\newblock \href {https://doi.org/10.1515/9783110270785}
  {\path{doi:10.1515/9783110270785}}.

\bibitem{Burton_Pachner_sphere}
Benjamin~A. Burton.
\newblock The {Pachner} graph and the simplification of 3-sphere
  triangulations.
\newblock In {\em Proceedings of the 27th {ACM} Symposium on Computational
  Geometry}, pages 153--162. Association for Computing Machinery, 2011.
\newblock \href {https://doi.org/10.1145/1998196.1998220}
  {\path{doi:10.1145/1998196.1998220}}.

\bibitem{Burton_heuristics}
Benjamin~A. Burton.
\newblock Computational topology with {Regina}: Algorithms, heuristics and
  implementations.
\newblock In {\em Geometry and Topology Down Under}, volume 597 of {\em
  Contemporary Mathematics}, pages 195--224. American Mathematical Society,
  2013.
\newblock \href {https://doi.org/10.1090/conm/597}
  {\path{doi:10.1090/conm/597}}.

\bibitem{Burton_350knots}
Benjamin~A. Burton.
\newblock {The Next 350 Million Knots}.
\newblock In Sergio Cabello and Danny~Z. Chen, editors, {\em 36th International
  Symposium on Computational Geometry (SoCG 2020)}, volume 164 of {\em Leibniz
  International Proceedings in Informatics (LIPIcs)}, pages 25:1--25:17.
  Schloss Dagstuhl -- Leibniz-Zentrum f{\"u}r Informatik, 2020.
\newblock \href {https://doi.org/10.4230/LIPIcs.SoCG.2020.25}
  {\path{doi:10.4230/LIPIcs.SoCG.2020.25}}.

\bibitem{Regina}
Benjamin~A. Burton, Ryan Budney, William Pettersson, et~al.
\newblock Regina: Software for low-dimensional topology.
\newblock \url{https://regina-normal.github.io/}, 1999--2026.

\bibitem{Mesmay_hard_unknot}
Benjamin~A. Burton, Hsien-Chih Chang, Maarten Löffler, Clément Maria, Arnaud
  de~Mesmay, Saul Schleimer, Eric Sedgwick, and Jonathan Spreer.
\newblock Hard diagrams of the unknot.
\newblock {\em Exp. Math.}, 33(3):482--500, 2024.
\newblock \href {https://doi.org/10.1080/10586458.2022.2161676}
  {\path{doi:10.1080/10586458.2022.2161676}}.

\bibitem{Burton_experimental_poly}
Benjamin~A. Burton and Melih Ozlen.
\newblock A fast branching algorithm for unknot recognition with experimental
  polynomial-time behaviour, 2012.
\newblock To appear in \emph{Math. Program.}
\newblock \href {https://arxiv.org/abs/1211.1079} {\path{arXiv:1211.1079}}.

\bibitem{Cantarella_simplification}
Jason Cantarella, Henrik Schumacher, and Clayton Shonkwiler.
\newblock Hard unknots are often easy from a different perspective, 2026.
\newblock \href {https://arxiv.org/abs/2607.28772} {\path{arXiv:2607.28772}}.

\bibitem{Lackenby_upper_reidemeister}
Alexander Coward and Marc Lackenby.
\newblock An upper bound on {Reidemeister} moves.
\newblock {\em Am. J. Math.}, 136(4):1023--1066, 2014.
\newblock \href {https://doi.org/10.1353/ajm.2014.0027}
  {\path{doi:10.1353/ajm.2014.0027}}.

\bibitem{SnapPy}
Marc Culler, Nathan~M. Dunfield, Matthias Goerner, and Jeffrey~R. Weeks.
\newblock Snap{P}y, a computer program for studying the geometry and topology
  of $3$-manifolds.
\newblock Available at \url{http://snappy.computop.org} (2026).

\bibitem{SnapPy_doc}
Marc Culler, Nathan~M. Dunfield, Matthias Goerner, Jeffrey~R. Weeks, et~al.
\newblock Census manifolds.
\newblock Accessed: 2026-11-01.
\newblock URL: \url{https://snappy.computop.org/}.

\bibitem{SnapPy_doc_link}
Marc Culler, Nathan~M. Dunfield, Matthias Goerner, Jeffrey~R. Weeks, et~al.
\newblock Links: planar diagrams and invariants.
\newblock Accessed: 2026-11-01.
\newblock URL:
  \url{https://snappy.computop.org/spherogram.html\#the-link-class}.

\bibitem{Regina_doc}
The~Regina development team.
\newblock Regina 7.4.1 calculation engine.
\newblock \url{https://regina-normal.github.io/engine-docs/}, 1999--2023.
\newblock Accessed: 2026-11-01.

\bibitem{Dunfield_link_exterior}
Nathan Dunfield, Malik Obeidin, and Cameron Rudd.
\newblock Computing a link diagram from its exterior.
\newblock {\em Discrete Comput. Geom.}, 71:121--159, 2024.
\newblock \href {https://doi.org/10.1007/s00454-023-00533-w}
  {\path{doi:10.1007/s00454-023-00533-w}}.

\bibitem{Dynnikov_arc}
I.~A. Dynnikov.
\newblock Arc-presentations of links: Monotonic simplification.
\newblock {\em Fund. Math.}, 190(1):29--76, 2006.
\newblock \href {https://doi.org/10.4064/fm190-0-3}
  {\path{doi:10.4064/fm190-0-3}}.

\bibitem{Freedman_unknot}
Michael~H. Freedman, Zheng-Xu He, and Zhenghan Wang.
\newblock M\"{o}bius energy of knots and unknots.
\newblock {\em Ann. Math.}, 139(1):1--50, 1994.
\newblock \href {https://doi.org/10.2307/2946626} {\path{doi:10.2307/2946626}}.

\bibitem{GAP}
The {GAP} {G}roup.
\newblock {\em {GAP} -- {G}roups, {A}lgorithms, and {P}rogramming, {V}ersion
  4.16.1}, 2026.
\newblock URL: \url{https://www.gap-system.org}.

\bibitem{Goeritz_unknot}
Lebrecht Goeritz.
\newblock Bemerkungen zur {Knotentheorie}.
\newblock {\em Abh. Math. Semin. Univ. Hambg.}, 10:201--210, 1934.
\newblock \href {https://doi.org/10.1007/BF02940674}
  {\path{doi:10.1007/BF02940674}}.

\bibitem{Gordon_Luecke}
C.~McA. Gordon and J.~Luecke.
\newblock Knots are determined by their complements.
\newblock {\em J. Am. Math. Soc.}, 2:371--415, 1989.
\newblock \href {https://doi.org/10.1090/S0894-0347-1989-0965210-7}
  {\path{doi:10.1090/S0894-0347-1989-0965210-7}}.

\bibitem{Hatcher_algebraic_topology}
Allen Hatcher.
\newblock {\em Algebraic topology}.
\newblock Cambridge University Press, Cambridge ; New York, 2002.

\bibitem{He_factorisation}
Alexander He, Eric Sedgwick, and Jonathan Spreer.
\newblock {A Practical Algorithm for Knot Factorisation}.
\newblock In Oswin Aichholzer and Haitao Wang, editors, {\em 41st International
  Symposium on Computational Geometry (SoCG 2025)}, volume 332 of {\em Leibniz
  International Proceedings in Informatics (LIPIcs)}, pages 55:1--55:15.
  Schloss Dagstuhl -- Leibniz-Zentrum f{\"u}r Informatik, 2025.
\newblock \href {https://doi.org/10.4230/LIPIcs.SoCG.2025.55}
  {\path{doi:10.4230/LIPIcs.SoCG.2025.55}}.

\bibitem{He_factorisation_arxiv}
Alexander He, Eric Sedgwick, and Jonathan Spreer.
\newblock A practical algorithm for knot factorisation, 2025.
\newblock \href {https://arxiv.org/abs/2504.03942} {\path{arXiv:2504.03942}}.

\bibitem{Thistlethwaite_table}
Jim Hoste, Morwen Thistlethwaite, and Jeff Weeks.
\newblock The first 1,701,936 knots.
\newblock {\em Math. Intell.}, 20:33--48, 1998.
\newblock \href {https://doi.org/10.1007/BF03025227}
  {\path{doi:10.1007/BF03025227}}.

\bibitem{Kasel_braid_group}
Christian Kassel and Vladimr Turaev.
\newblock {\em Braid groups}.
\newblock Graduate Texts in Mathematics. Springer, 2008.
\newblock \href {https://doi.org/10.1007/978-0-387-68548-9}
  {\path{doi:10.1007/978-0-387-68548-9}}.

\bibitem{Kauffman_untangling}
Louis~H. Kauffman and Sofia Lambropoulou.
\newblock {\em Hard unknots and collapsing tangles}, pages 187--247.
\newblock World Scientific, 2011.
\newblock \href {https://doi.org/10.1142/9789814313001_0009}
  {\path{doi:10.1142/9789814313001_0009}}.

\bibitem{Kuperberg_elem_rec}
Greg Kuperberg.
\newblock Algorithmic homeomorphism of 3-manifolds as a corollary of
  geometrization.
\newblock {\em Pacific J. Math.}, 301(1):189--241, 2019.
\newblock \href {https://doi.org/10.2140/pjm.2019.301.189}
  {\path{doi:10.2140/pjm.2019.301.189}}.

\bibitem{Lackenby_Poly_bound}
Marc Lackenby.
\newblock A polynomial upper bound on {Reidemeister} moves.
\newblock {\em Ann. Math.}, 182(2):491--564, 2015.
\newblock \href {https://doi.org/10.4007/annals.2015.182.2.3}
  {\path{doi:10.4007/annals.2015.182.2.3}}.

\bibitem{Lunel_splitting_socg}
Corentin Lunel, Arnaud de~Mesmay, and Jonathan Spreer.
\newblock {Hard Diagrams of Split Links}.
\newblock In Oswin Aichholzer and Haitao Wang, editors, {\em 41st International
  Symposium on Computational Geometry (SoCG 2025)}, volume 332 of {\em Leibniz
  International Proceedings in Informatics (LIPIcs)}, pages 67:1--67:17.
  Schloss Dagstuhl -- Leibniz-Zentrum f{\"u}r Informatik, 2025.
\newblock \href {https://doi.org/10.4230/LIPIcs.SoCG.2025.67}
  {\path{doi:10.4230/LIPIcs.SoCG.2025.67}}.

\bibitem{Lunel_splitting}
Corentin Lunel, Arnaud de~Mesmay, and Jonathan Spreer.
\newblock Hard diagrams of split links.
\newblock {\em Discrete Comput. Geom.}, 76:1335--1360, 2026.
\newblock \href {https://doi.org/10.1007/s00454-026-00827-9}
  {\path{doi:10.1007/s00454-026-00827-9}}.

\bibitem{book_Matveev}
Sergei Matveev.
\newblock {\em Algorithmic topology and classification of 3-manifolds},
  volume~9 of {\em Algorithms and Computation in Mathematics}.
\newblock Springer, second edition, 2007.
\newblock \href {https://doi.org/10.1007/978-3-540-45899-9}
  {\path{doi:10.1007/978-3-540-45899-9}}.

\bibitem{Moise_Geometric_2-3}
Edwin~E. Moise.
\newblock {\em Geometric Topology in Dimensions 2 and 3}.
\newblock Springer, first edition, 1977.
\newblock \href {https://doi.org/10.1007/978-1-4612-9906-6}
  {\path{doi:10.1007/978-1-4612-9906-6}}.

\bibitem{Ochiai_proj_unknot}
Mitsuyuki Ochiai.
\newblock Non-trivial projections of the trivial knot.
\newblock In {\em Algorithmique, topologie et g{\'e}om{\'e}trie
  alg{\'e}briques}, number 192 in Ast{\'e}risque, pages 7--10. Soci{\'e}t{\'e}
  math{\'e}matique de France, 1990.
\newblock URL: \url{https://www.numdam.org/item/AST_1990__192__7_0/}.

\bibitem{Pachner_eq}
Udo Pachner.
\newblock {P.L.} homeomorphic manifolds are equivalent by elementary shellings.
\newblock {\em Europ. J. Combinatorics}, 12(2):129--145, 1991.
\newblock \href {https://doi.org/10.1016/S0195-6698(13)80080-7}
  {\path{doi:10.1016/S0195-6698(13)80080-7}}.

\bibitem{Perelman_entropy}
Grisha Perelman.
\newblock The entropy formula for the {R}icci flow and its geometric
  applications, 2002.
\newblock \href {https://arxiv.org/abs/math/0211159}
  {\path{arXiv:math/0211159}}.

\bibitem{Perelman_extinction_time}
Grisha Perelman.
\newblock Finite extinction time for the solutions to the {R}icci flow on
  certain three-manifolds, 2003.
\newblock \href {https://arxiv.org/abs/math/0307245}
  {\path{arXiv:math/0307245}}.

\bibitem{Perelman_surgery}
Grisha Perelman.
\newblock Ricci flow with surgery on three-manifolds, 2003.
\newblock \href {https://arxiv.org/abs/math/0303109}
  {\path{arXiv:math/0303109}}.

\bibitem{Petronio_moves}
Carlo Petronio and Adolfo Zanellati.
\newblock Algorithmic simplification of knot diagrams: New moves and
  experiments.
\newblock {\em J. Knot Theory Ramif.}, 25(10):1650059, 2016.
\newblock \href {https://doi.org/10.1142/S0218216516500590}
  {\path{doi:10.1142/S0218216516500590}}.

\bibitem{Piergallini_pachner_eq}
Riccardo Piergallini.
\newblock Standard moves for standard polyhedra and spines.
\newblock In {\em III Convegno Nazionale Di Topologia: Trieste, 9-12 Giugno
  1986 : Atti}, number~18 in Rend. Circ. Mat. Palermo (2) Suppl., pages
  391--414, 1988.
\newblock \href {https://doi.org/11581/244540} {\path{doi:11581/244540}}.

\bibitem{Rolfsen_Knots}
Dale Rolfsen.
\newblock {\em Knots and links}.
\newblock AMS Chelsea Publishing, 2003.
\newblock \href {https://doi.org/10.1090/chel/346}
  {\path{doi:10.1090/chel/346}}.

\bibitem{Schultens_intro_3manifolds}
Jennifer Schultens.
\newblock {\em Introduction to 3-manifolds}, volume 151 of {\em Graduate
  Studies in Mathematics}.
\newblock American Mathematical Society, 2014.
\newblock \href {https://doi.org/10.1090/gsm/151} {\path{doi:10.1090/gsm/151}}.

\bibitem{Knoodle}
Henrik Schumacher and Jason Cantarella.
\newblock Knoodle: fast knot simplification and classification.
\newblock Available at \url{https://github.com/HenrikSchumacher/Knoodle}
  (2025).

\bibitem{Thistlethwaite_prime}
Morwen Thistlethwaite.
\newblock The enumeration and classification of prime 20-crossing knots.
\newblock {\em Algebr. Geom. Topol.}, 25:329--344, 2025.
\newblock \href {https://doi.org/10.2140/agt.2025.25.329}
  {\path{doi:10.2140/agt.2025.25.329}}.

\bibitem{Question_mathover_hard_unknot}
Timothy~Gowers (\url{https://mathoverflow.net/users/1459/gowers}).
\newblock Are there any very hard unknots?
\newblock MathOverflow.
\newblock URL:
  \url{https://mathoverflow.net/questions/53471/are-there-any-very-hard-unknots/500031\#500031}.

\bibitem{Reidemeister_reide_th}
Kurt van Reidemeister.
\newblock Elementare {B}egr{\"u}ndung der {K}notentheorie.
\newblock {\em Abh. Math. Sem. Univ. Hamburg}, 5:24--32, 1927.
\newblock \href {https://doi.org/10.1007/BF02952507}
  {\path{doi:10.1007/BF02952507}}.

\bibitem{Vernitski_petal_unknot}
Alexei Vernitski.
\newblock Some petal diagrams of the unknot are hard, 2026.
\newblock \href {https://arxiv.org/abs/2610.01596} {\path{arXiv:2610.01596}}.

\bibitem{Vernitski_hard_braids}
Alexei Vernitski.
\newblock There are hard braids, 2026.
\newblock \href {https://arxiv.org/abs/2611.27472} {\path{arXiv:2611.27472}}.

\end{thebibliography}

\appendix

\section{Visualisation of the pinch edge move}
\label{app_pinched_desc}

The pinch edge move is used in \Regina{}'s \twrfont{minimiseVertices()} function for triangulations of $3$-manifolds, and can be traced back to Jeff Weeks' original SnapPea kernel.
This move uses a two-tetrahedron gadget which does not seem to be illustrated elsewhere, so we provide a visualisation here which we hope will be of use.
As explained in the documentation for \Regina{}'s \twrfont{pinchEdge()} function, for an internal edge $e$ whose endpoints are distinct, pinching $e$ is the same as collapsing $e$, except that pinching the edge is always possible.

The move begins by ``opening'' a triangle $t$ containing $e$.
Here, opening the triangle means ungluing the interiors of the triangular faces glued on $t$, but leaving the boundary of $t$ glued.
The two unglued triangular faces together form a $2$-sphere in the boundary, so we could recover the original $3$-manifold by gluing a ball to this $2$-sphere.
However, the pinch edge move instead proceeds by gluing a ``pinched ball'', meaning a ball which has had a single diameter collapsed to a point via the quotient topology;
the gluing identifies the endpoints of the collapsed diameter with the endpoints of $e$, and hence achieves the desired effect of collapsing (an internal curve parallel to) $e$.
An alternative description of the pinched ball is as the degenerate solid torus of revolution given by the inequality $\left(\sqrt{x^2+y^2}-1\right)^2 + z^2 \leq 1$.

\begin{figure}[htbp]
\begin{center}
\includegraphics[scale=1]{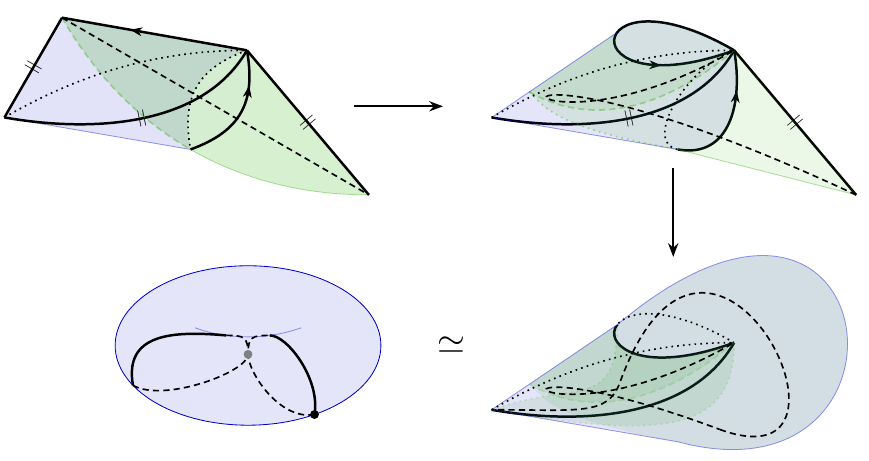}
\caption{Construction of the two-tetrahedron pinched ball gadget which lies at the heart of the pinch edge operation.
In the bottom left, the two vertices of the gadget marked by filled circles.}
\label{pic_def_gadget}
\end{center}
\end{figure}

The gadget mentioned above is nothing more than a two-tetrahedron triangulation of a pinched ball.
We visualise the construction in \cref{pic_def_gadget}.
Our visualisation begins in the top left with the starting position for the $2$--$1$ move.
Following the arrows then shows how to glue an additional pair of faces together to construct the desired two-tetrahedron gadget, which is homeomorphic to the pinched ball shown in the bottom left.
In detail, the additional gluing identifies the following faces:
\emph{(a)} the blue face bounded by two edges marked by {\footnotesize $||$} and one edge marked by an arrow, and
\emph{(b)} the green cone face containing the edge marked by {\footnotesize $||$}.

\begin{figure}[htbp]
\begin{center}
\includegraphics[scale=1]{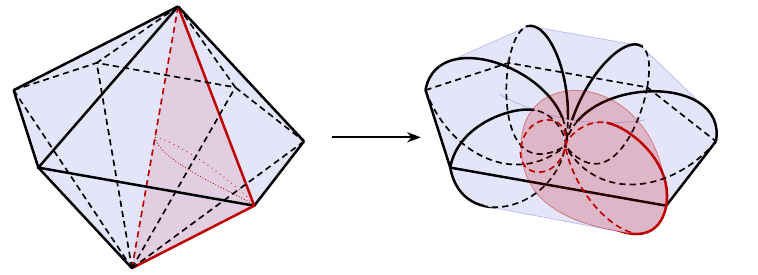}
\caption{The pinch edge move proceeds by ungluing a triangle (coloured red on the left), and then filling in the resulting hole with the gadget (coloured red on the right) from \cref{pic_def_gadget}.}
\label{pic_detail_pinch}
\end{center}
\end{figure}

Observe that the boundary of the two-tetrahedron pinched ball gadget is combinatorially equivalent to an opened triangle with two vertices identified.
To ensure that the endpoints of $e$ are identified (rather than the endpoints of some other edge),
the pinch edge move uses the gluing that identifies $e$ with the edge (marked by an arrow in the top two pictures of \cref{pic_def_gadget}) which forms a loop in the gadget's boundary.
See also \cref{pic_detail_pinch}.

\section{Full description of \texorpdfstring{\thard{2}}{2-hard} certifications}
\label{app_hard_examples}

We detail here the construction of two triangulations certified to be \thard{2} as well as some data on their connected component in the truncated Pachner graph at height $+2$.
To illustrate how quickly the certification of \thard{2}ness can become intractable depending on the number of tetrahedra in the triangulation, we include here the attempt run on a $39$-tetrahedron \vrehard\ triangulation of $\Sp^3$ which ran out of walltime.

\subsection{\texorpdfstring{$32$}{32}-tetrahedra triangulation}
\begin{figure}[htbp]
\begin{center}
\includegraphics[scale=1]{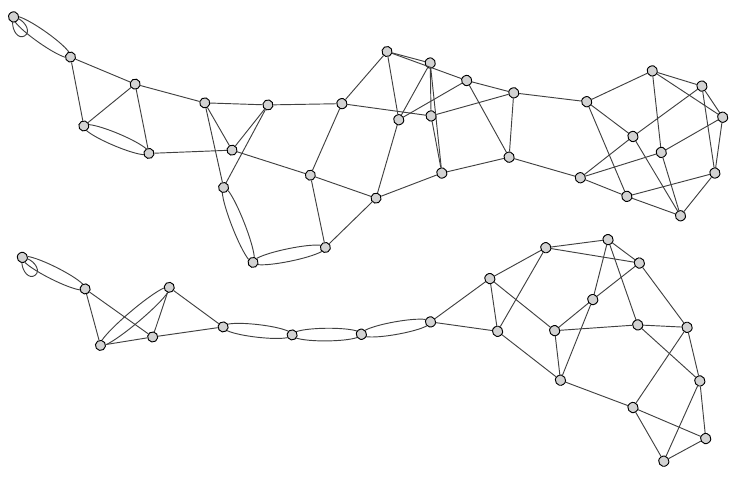}
\caption{Dual graph for the first ever \thard{2} triangulations of $\Sp^3$, and the dual graph of the solid torus from which it stems.}
\label{pic_32_2hard_bis}
\end{center}
\end{figure}

Our first \thard{2} triangulations, called $S_{32}$, has $32$ tetrahedra; its isomorphism signature is \texttt{\seqsplit{GLLAwPLwPwzzPMAAvMvAQQccdecegikilnnnqrttutvuvyzDBCFDEFEFhsmrqmfhnkpijlquffsasaoshahnvgocb}}.
Its dual graph is shown on top of Figure~\ref{pic_32_2hard_bis}.
It was obtained with Procedure~\ref{meth_filling} by attaching a figure-eight knot exterior to a \rehard\ solid torus with $23$ tetrahedra whose isomorphism signature is \texttt{\seqsplit{xLLAAMzvMLvAQzPkicdecefghiklnrrpsrttwvwwhsmrqjhhhnxoqnvnwaljjnv}}. 
It was then certified \vrehard\ after some modifications which led to the removal of one vertex.
The dual graph of this triangulation of the solid torus is pictured on bottom of Figure~\ref{pic_32_2hard_bis}.

\begin{figure}[htbp]
\begin{center}
\includegraphics[scale=1]{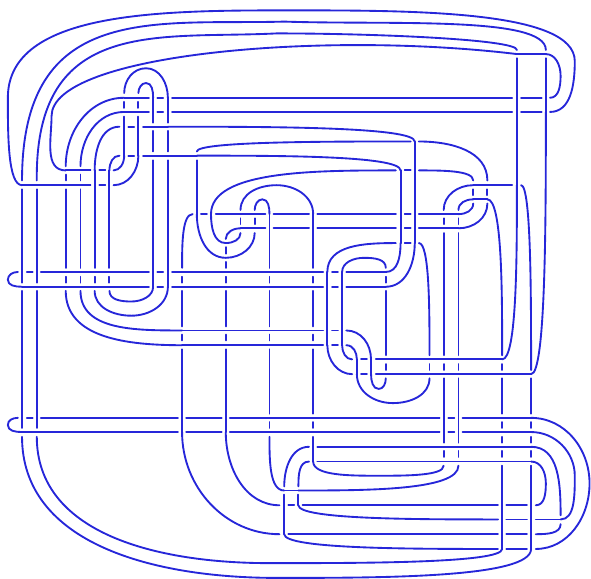}
\caption{A $164$-crossing diagram of the unknot.}
\label{pic_unknot_692}
\end{center}
\end{figure}

This triangulation of the solid torus was obtained by Procedure~\ref{meth_torus} from the hard diagram of the unknot obtained with Procedure~\ref{meth_unknot} combining the knots $K15n20056$ and $K15n119694$ from \SnapPy 's nomenclature.
This diagram has $164$ crossings; it is pictured in Figure~\ref{pic_unknot_692}. The \Regina\ knot/link signature of this diagram is \texttt{\seqsplit{-cKcaabacadaeafagahaiajakalamanaoapaqarasatauavawaxayazaraAaBasavaCaDaEaFaGaHaIaJaKaLaMaNaOalaPaQaiaRaJaSaTaUaVaMaWaXaNaYaZa0a1a2a3aTa4a5aUaZa6a7a8a9a+a-ayaxaabbbcbdbebfb0a3agbIahbhaibjbgakbHalb2a1ambnbobpbqbrbwazasbtbubvbwbxbYaVaybzbSagblbmbfb6axbOaAbBbLayb5a4azbKaCbjaDbEbkaAbXaWaBbCbRahbkbFbGbHbIbJbuataKbLbqasb-aabrbCaJbKbBaAaLbMbNbObPbPaEbDbQaibjbQbRbSbTbUbVbWbXbYbZbPbma0b1b2b3bpaMb4b5b6b7b8b9b+b-bIbDaqbbbacbcccdcecfc8avb1bgchc2bub9abcicjcccfckcebnbGaFblcmcnccaTbocXbpcqc6b9brcscncdaSbZbtcuc4b-bvcwclcfaQbRbeamcxcyc+b5bzcAcYbocUbbaBcCc8b7bDcEcWbVbaaBcscxcwcGbFaobdbFcecdcGcHcac+atb3bIcJc0bwb7akcFcGcjcicHccbpbEaHbvcycrcCcDcqczcucNboaIchcgcJcnaObtcAcpcEcVY-8W8WWZmZ8ppp-88pZmZddpdp-t9adZaZWWadpZmmZjpmWWWmWmmadyvwAwAAzMzwLLLvwwLzMzPPLPLv5pQPzQzAAQXLzMMzLLMAAAMAMMk}}.

\begin{figure}[htbp]
\begin{center}
\includegraphics[scale=0.45]{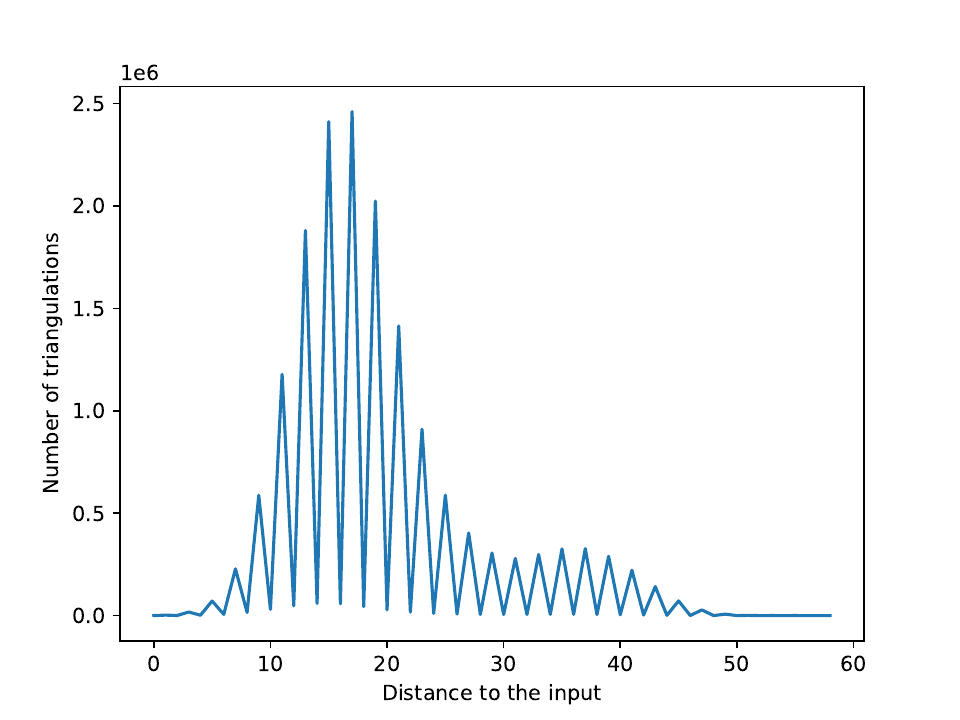}
\includegraphics[scale=0.45]{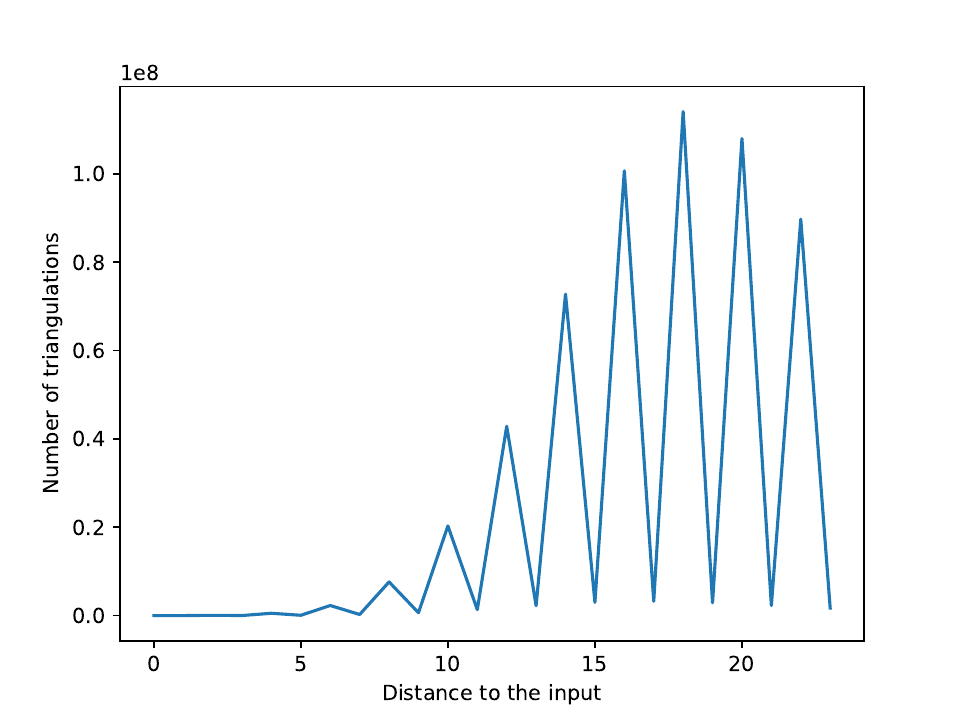}
\caption{The number of triangulations in the components of $\pachner_1^{34}(\Sp^3)$ (left) and $\pachner_1^{35}(\Sp^3)$ (right) containing $S_{32}$.
The triangulations are grouped by distance to $S_{32}$.}
\label{pic_32hard_spheres}
\end{center}
\end{figure}

The certification of \thard{2}ness of $S_{32}$ took $30$m (and takes $10$m with \twrfont{simplifyExhaustive(2)}) on a supercomputer running $48$ parallel threads and used only $4$GB of RAM.
The connected component of $S_{32}$ in $\pachner_1^{34}(\Sp^3)$ contains $16~843~779$ triangulations, among which $2940$ have $32$ tetrahedra.
The distribution of the number of triangulations in spheres of increasing radius centred at $S_{32}$ in $\pachner_1^{34}(\Sp^3)$ is depicted in  the left of Figure~\ref{pic_32hard_spheres}.
This number falls to $0$ at distance $59$.
The saw-teeth distribution of this distribution can be surprising at first, but the Pachner graph is bipartite: every Pachner move modifies the number of tetrahedra in the triangulation by $1$.
Hence, in the left of Figure~\ref{pic_32hard_spheres}, the number of triangulations in each sphere of even radius contains both spheres with $32$ tetrahedra (there are a total of $2940$ of them) and spheres with $34$ tetrahedra while the spheres at odd distance only contain triangulations with $33$ tetrahedra.

We tried to certify \thard{3}ness of $S_{32}$ using the same algorithm, but it turns out that a reducing path to a trivial triangulation of $\Sp^3$ becomes available at distance $25$ of $\Sp^3$ in $\pachner_1^{35}(\Sp^3)$; thus, this example is not \thard{3}. 
To illustrate how strong the increase in the number of triangulations in spheres centred at $S_{32}$ in $\pachner_1^{35}(\Sp^3)$ depending on the radius is, we show this distribution up to distance $25$ of $\Sp^3$ in the right of Figure~\ref{pic_32hard_spheres}.
Furthermore, this research ended after $23$h of walltime and used around $122$GB of RAM.

\clearpage
\subsection{\texorpdfstring{$33$}{33}-tetrahedra triangulation}

\begin{figure}[htbp]
\begin{center}
\includegraphics[scale=1]{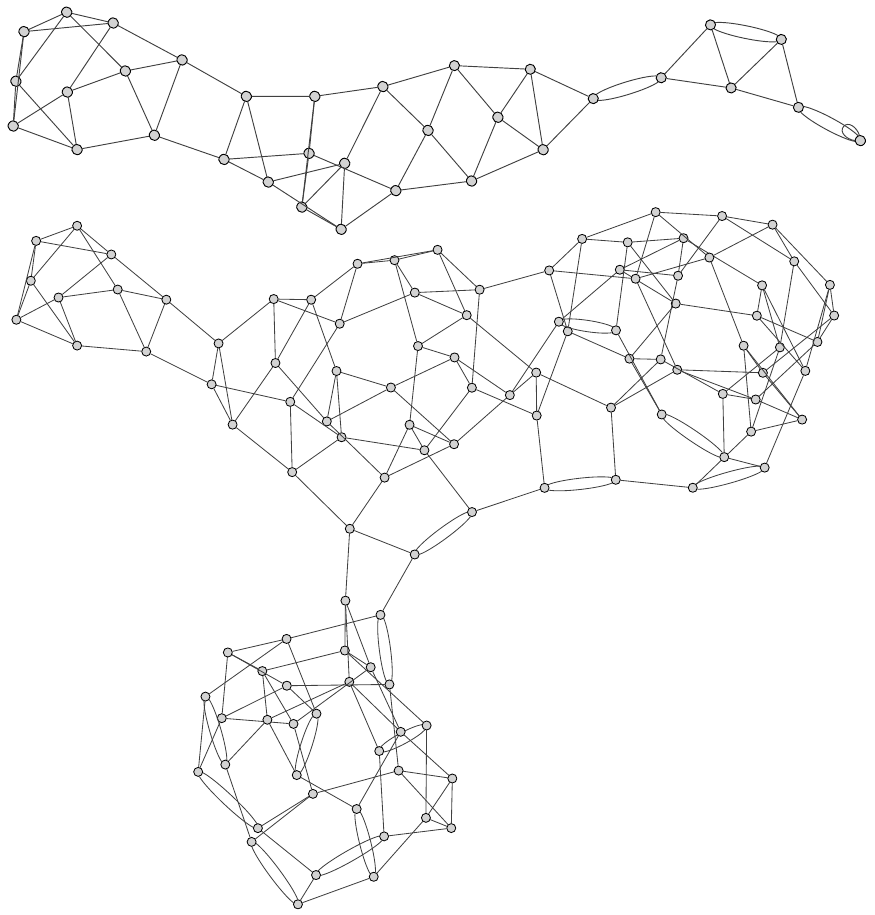}
\caption{Top: dual graphs of $S_{33}$, a \thard{2} triangulations of $\Sp^3$.
Bottom: dual graph of $S'_{33}$, the triangulation which got reduced to $S_{33}$ by \twrfont{simplifyUpDown()}.}
\label{pic_33_2hard_constr}
\end{center}
\end{figure}

The second \thard{2} triangulation, called $S_{33}$, that we obtained was produced by applying \twrfont{simplifyUpDown()} to a triangulation obtained with Procedure~\ref{meth_filling} has $33$ tetrahedra; its isomorphism signature is \texttt{\seqsplit{HLLAAwLwPPwvwQAAMLvPwQQcdecefgikklmonsrttvtwvwyADEDEGFFGGhsmrqjhnannxnnnfhqeebjbbidaijcckbr}}.
The dual graph of $S_{33}$ is displayed on top of Figure~\ref{pic_33_2hard_constr}.
It was obtained by simplifying a \rehard\ triangulation $S'_{33}$ of $\Sp^3$ using \twrfont{simplifyUpDown()} with $114$ tetrahedra until we got the \vrehard\ triangulation $S_{33}$ with $33$ tetrahedra.
The isomorphism signature of $S'_{33}$ is \texttt{\seqsplit{-cYbLLvLLvMvPAwwzvQzPQQQAQzLvvvwzwQMvAvMPvALwPLPQPwQzvMvzPvLPvwvQPQAAPMAMQzQQPQQcaeaiaiaoamataqasasanaraqaraDaCaDawawaFaxayaGaGaAaCaAaDaBaBaEaFaFaIaLaOaUaSaRaZaYaXaSa3aWa7a7aZa+a-a-a4a-aab9a+adb+aebdbcbibfbcbnbkbkbkbrbobwbvbwbubtbCbFbBbEbDbybzbxbybzbzbCbDbDbKbKbObHbKbLbNbMbNbQbPbPbSbNbSbRbQbTbWbXbUbVbWbVbXbXbiimvidmacoskcgaptbgxfspujbjkkvjpllprupwaadpugddrddlcvogsbgtvfddodalkpiadxkgfmnrrbjkjbbcfolisvvboofcngustrcadwggorco}}; its dual graph is shown on bottom of Figure~\ref{pic_33_2hard_constr}.

\begin{figure}[htbp]
\begin{center}
\includegraphics[scale=1]{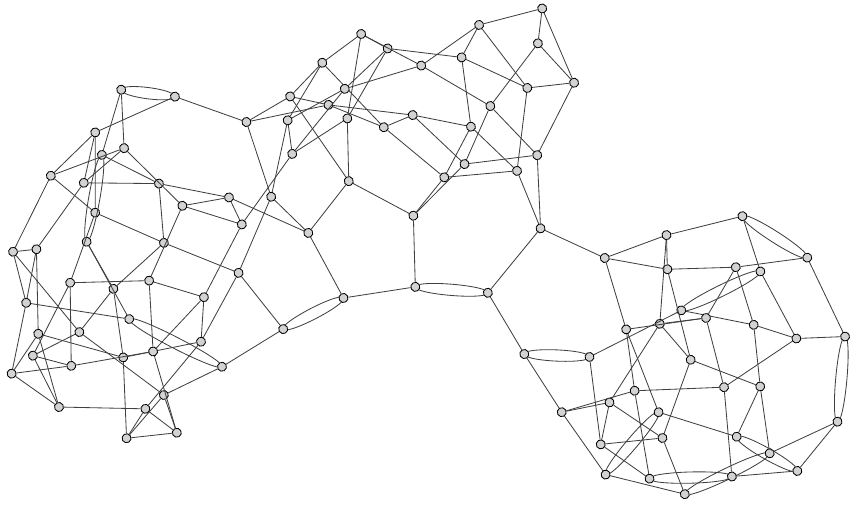}
\caption{Dual graph of the \rehard{} solid torus from which $S_{33}$ stems.}
\label{pic_33_2hard_torus}
\end{center}
\end{figure}

The triangulation $S'_{33}$ was obtained with Procedure~\ref{meth_filling} by attaching a figure-eight knot exterior to a \rehard\ solid torus with $104$ tetrahedra.
The isomorphism signature of this triangulation of the solid torus is \texttt{\seqsplit{-cObLLvLLvMvPAwwzMPPMMQPQALwvvLzzwMAzzvLPPfsQzwzvQQQMvvvvALLPMPzLAQQQQPQQkcaeaiaiaoamataqasasanaparazaBaxaxavaCaCawawayaFaAaBaAaGaDaDaGaFaFaIaJaOaRaVaPaTaZaYaSa2aWaYa-a0a3a1a3acbab+a-a9ahbebmbcbebcbbbmbdbkbmbjblbsbCbDbqbubvbxbwbxbBbzbzbKbIbxbDbAbJbCbEbCbIbFbEbKbMbHbLbJbMbLbNbKbNbNbiimvidmacosgbmpdhaifbgsajbjuosirkcpffurgahwiccqwkbbkcssrpddcdwbidcbgsmiuvvboofkfkuxseshaxaupvjbggcorakdq}}.
Its dual graph is pictured on Figure~\ref{pic_33_2hard_torus}.

\begin{figure}[htbp]
\begin{center}
\includegraphics[scale=1]{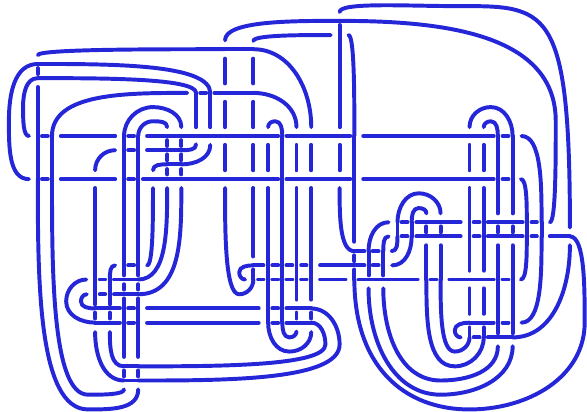}
\caption{A $140$-crossing diagram of the unknot.}
\label{pic_unknot_596}
\end{center}
\end{figure}

This triangulation of the solid torus was obtained by Procedure~\ref{meth_torus} from the hard diagram of the unknot obtained with Procedure~\ref{meth_unknot} combining the knots $K14n11512$ and $K14a15735$ from \SnapPy 's nomenclature.
This diagram with $140$ crossings is pictured in Figure~\ref{pic_unknot_596}.
Its knot/link signature is \texttt{\seqsplit{-cmcaabacadaeafagahaiajakalamanaoapaqarasatauavawaxayazaAaBaCaoaDaEaFaGaraHaIaJaKaLaMasavaNaOawaPaQaRaaalaSazaTaUaKaJaVaWaAaXamaEaYaZaFa0aRa1a2a3a4adaia5a6a7a8a9a+a-aabbbcb6adbebfbgbhbibjbkblbmbnbobpbqbrbsbtbubkbjbvbwbxbybzbdb7a+agbAbBbCbwbtbDbEbmbFb-acbGbjaca2aHbIbJbpbKbLbqbMbNbOb3a4aPbQbRbrbSbTbobUbVbWb1abakaXbbbabYbnbZb0bsbxb1b2b3bfb9a8aeb4b5b1bCb6biblb7bDb0bSbLbKbTbZbEb7bubvb6bBb2b8b4bzb5aGbXbYbFbhbAb3b8b5bybhaeaPbObHbWbQa9bGa+b-bDanaacBabcccIaLadcecyafcUbJbMbRbgafaQbNbIbVbgcxahcicuatajcdcUaVacckcqa+bZaYa-bpalcbcWaTaechcOaNaicjcMaHakclcCaacXaSafcgcPa9b0a-EZmZmZSnZmrap5m8mpmZmdmmZmdpZdZjBGiZm-EZmZmZmdlQzMzMzMMzM5PLnMwMdNzvzwwvMXJzPzLPgMzMlQzMzMzMj}}.

\begin{figure}[htbp]
\begin{center}
\includegraphics[scale=0.455]{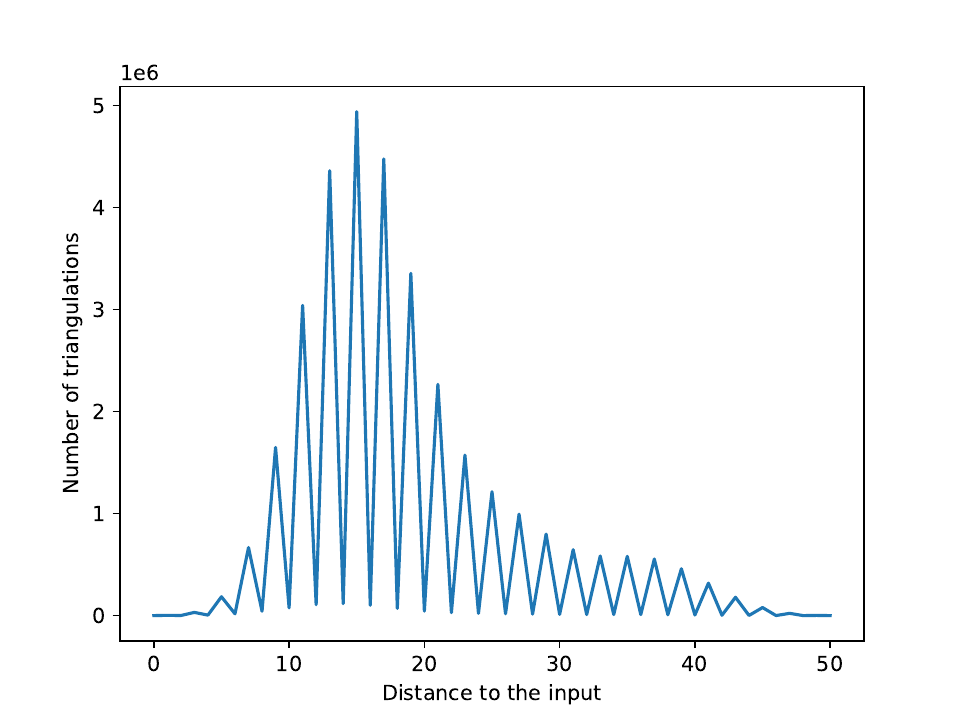}
\includegraphics[scale=0.455]{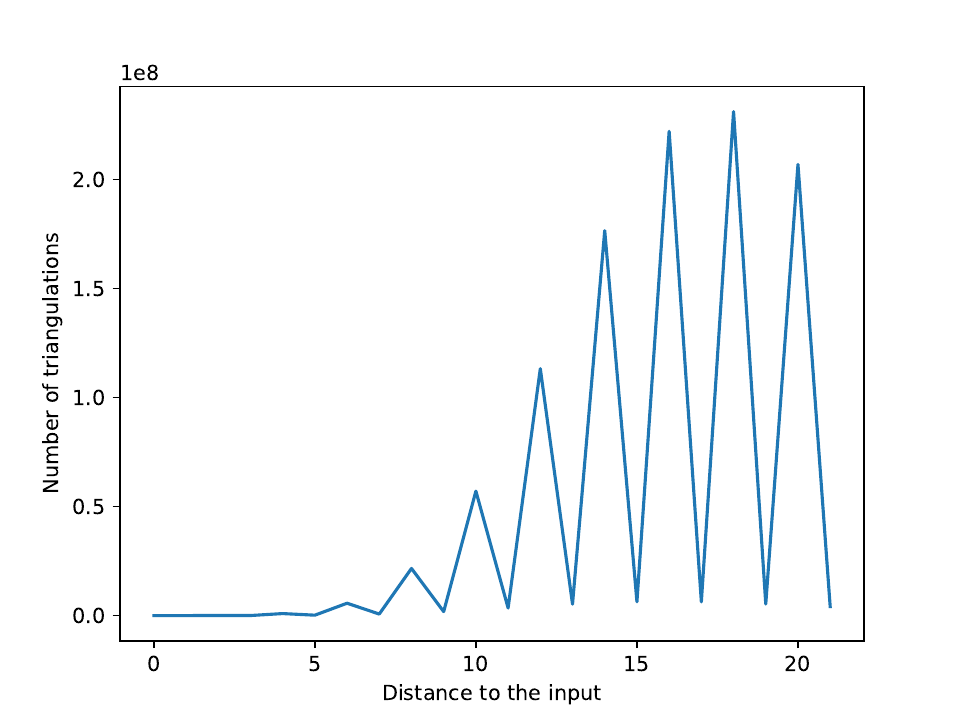}
\caption{The number of triangulations in the components of $\pachner_1^{35}(\Sp^3)$ (left) and $\pachner_1^{36}(\Sp^3)$ (right) containing $S_{33}$.
The triangulations are grouped by distance to $S_{33}$.
The distribution on the left is exhaustive while it has been aborted at distance $22$ on the right.}
\label{pic_33hard_spheres}
\end{center}
\end{figure}

The certification of \thard{2}ness of $S_{33}$ took $1$h (and $20$m using \twrfont{simplifyExhaustive(2)}) on a supercomputer running $48$ parallel threads and used around $7$GB of RAM.
The connected component of $S_{33}$ in $\pachner_1^{35}(\Sp^3)$ contained $33~692~664$ triangulations, among which $5760$ have $33$ tetrahedra.
This number falls to $0$ at distance $51$.
We also tried to certify the \thard{3}ness of $S_{33}$ but we ran out of $48$h of walltime; this used $244$GB of RAM.
During this partial exploration, which was aborted during the exploration of triangulations at distance $22$ of $S_{33}$, $1~068~776~380$ triangulations were seen.
The distribution of these triangulations in both truncated Pachner graphs depending on distance to $S_{33}$ are displayed in Figure~\ref{pic_33hard_spheres}.

\FloatBarrier
\subsection{\texorpdfstring{$30$}{30}-tetrahedra triangulation}

\begin{figure}[htbp]
\begin{center}
\includegraphics[scale=1]{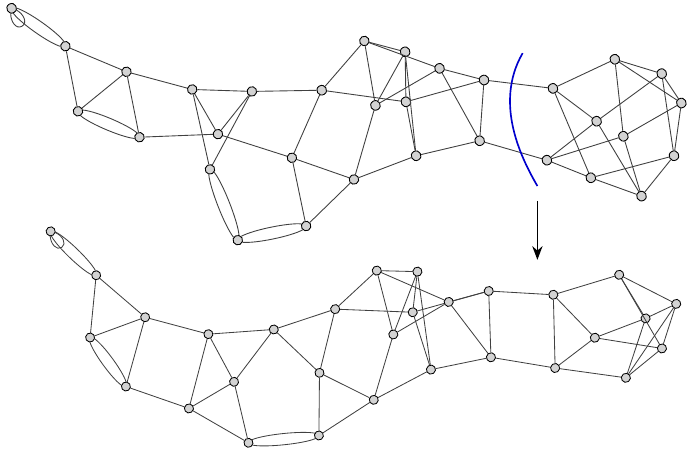}
\caption{$30$-tetrahedron \thard{2} triangulations of $\Sp^3$.}
\label{pic_30_2hard_constr}
\end{center}
\end{figure}

The \thard{2} triangulation $S_{30}$ was obtained by plugging a trefoil knot exterior instead of the exterior of the figure-eight knot in $S_{32}$.
This construction, as well as its dual, is illustrated in Figure~\ref{pic_30_2hard_constr}. 
It has $30$ tetrahedra and its isomorphism signature is \texttt{\seqsplit{ELLAwPvAAwwzPMQzLwLQQcdecegiijmmlnqrssusuvvxzDCBDCDChsmrqmfnmxinwaihggcvteardqrconr}}.

\begin{figure}[htbp]
\begin{center}
\includegraphics[scale=0.45]{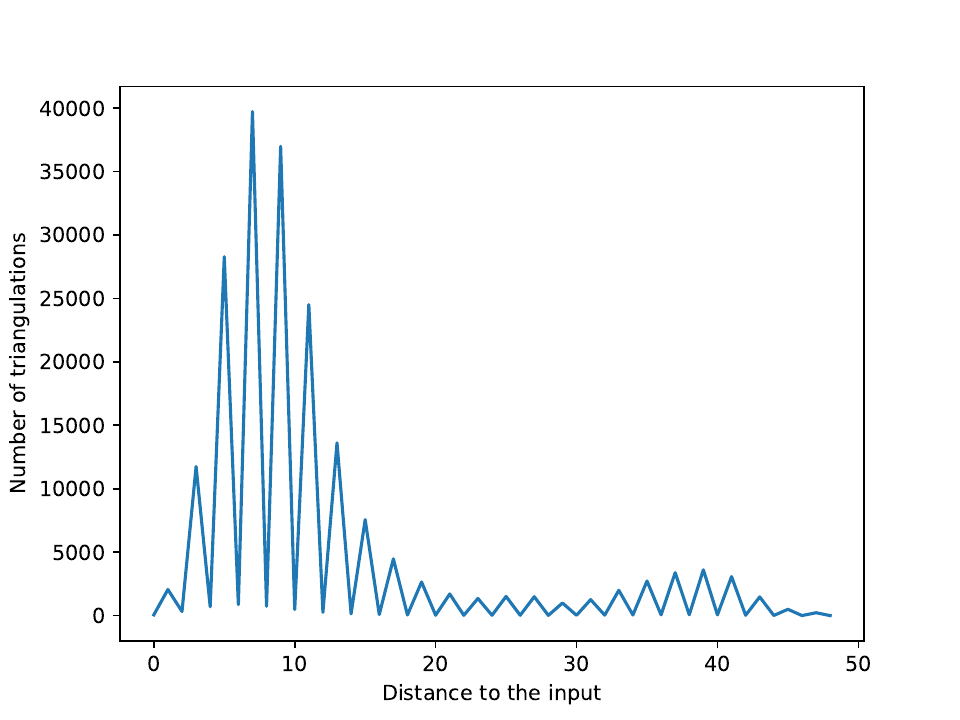}
\includegraphics[scale=0.45]{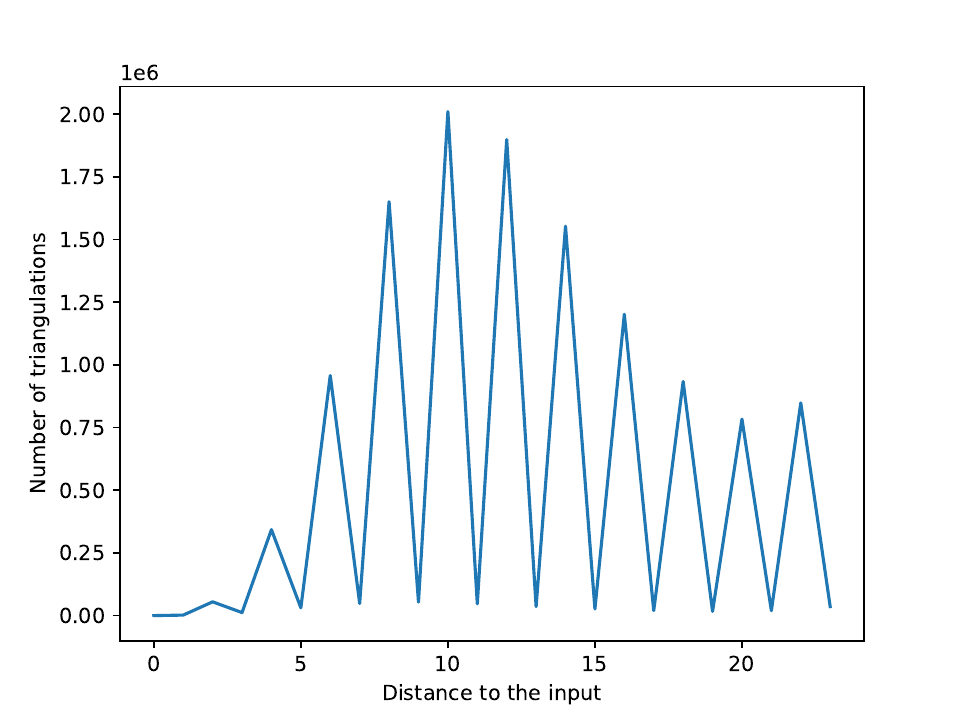}
\caption{The number of triangulations in the component of $\pachner_1^{32}(\Sp^3)$ containing $S_{30}$.
The triangulations are grouped by distance in $\pachner_1^{32}(\Sp^3)$ to $S_{30}$.
The distribution on the left is exhaustive while it has been restrained to distance $\leq 25$ on the right.}
\label{pic_30hard_spheres}
\end{center}
\end{figure}

The certification of \thard{2}ness of $S_{33}$ took less $1$min on a supercomputer running $48$ parallel threads and used around $7$GB of RAM. 
The connected component of $S_{30}$ in $\pachner_1^{32}(\Sp^3)$ contained only $201~039$ triangulations, among which $20$ have $30$ tetrahedra, which is strikingly less than the examples $S_{32}$ and $S_{33}$.
The maximum distance to $S_{30}$ in $\pachner_1^{32}(\Sp^3)$ is $49$.
This triangulation is not \thard{3}, a triangulation leading to one with less tetrahedra exists at distance $25$ of $S{30}$. 
This is very similar to $S_{32}$ from which $S_{30}$ is constructed.
The distribution of the number of triangulations in spheres of increasing radius centred at $S_{33}$ in $\pachner_1^{35}(\Sp^3)$ is depicted in Figure~\ref{pic_30hard_spheres}.

\clearpage

\subsection{\texorpdfstring{$39$}{39}-tetrahedra triangulation}

\begin{figure}[htbp]
\begin{center}
\includegraphics[scale=0.8]{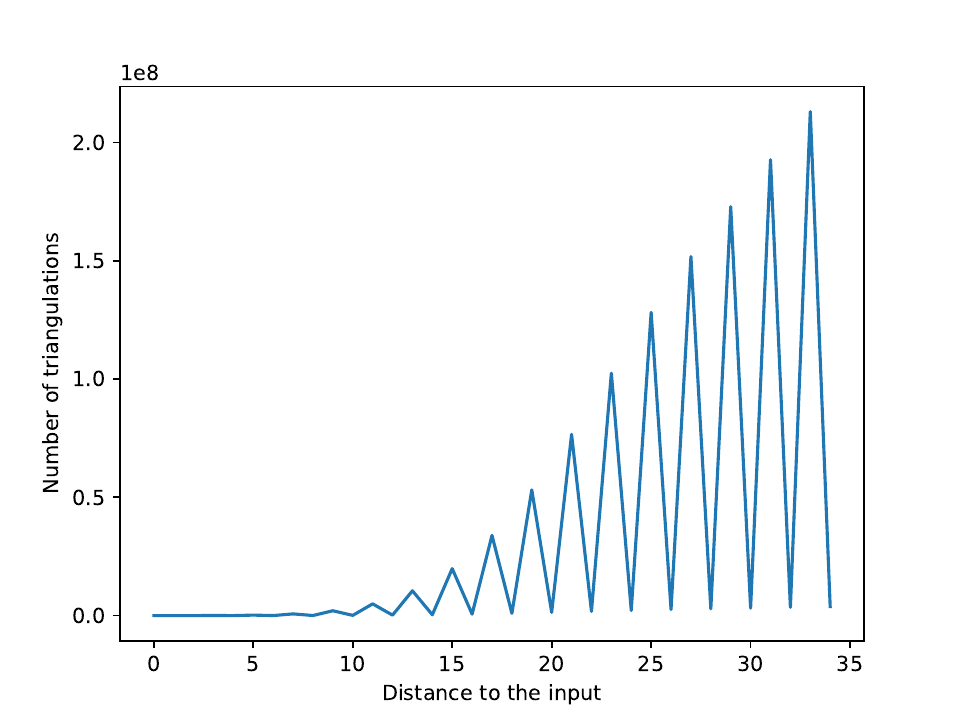}
\caption{The number of triangulations in the component of $\pachner_1^{41}(\Sp^3)$ containing $S_{39}$.
The triangulations are grouped by distance in $\pachner_1^{41}(\Sp^3)$ to $S_{39}$.}
\label{pic_39hard_spheres}
\end{center}
\end{figure}

We tried to certify the \thard{2}ness of a \vrehard\ triangulation of $\Sp^3$ which has $39$ tetrahedra and whose isomorphism signature is \texttt{\seqsplit{NLLLzvzMQPQvQLwvMzQvQAvvQQQccfejmlmlknolooqrsutxyzzBzDEEFDKJIKLLMMMlnhhpxigkknvnnsoetulskhddhhadldxcnahttnn}}.
Let us call this triangulation $S_{39}$.
Our certification algorithm ran on a supercomputer with $48$ parallel threads and ran out of time after $48$h during the exploration of the sphere of radius $35$ centred at $S_{39}$ in $\pachner_1^{41}(\Sp^3)$, it used around $300$GB of memory.
A total of $1~186~626~762$ triangulations were explored during the execution of the algorithm.
The distribution of the number of triangulations in spheres of increasing radius centred at $S_{39}$ in $\pachner_1^{41}(\Sp^3)$ is depicted in Figure~\ref{pic_39hard_spheres}.

\end{document}